\documentclass[journal]{new-aiaa}
\usepackage[utf8]{inputenc}
\usepackage{textcomp}
\usepackage{graphicx}
\usepackage{amsmath}
\usepackage{booktabs}
\usepackage{longtable,tabularx,array}
\usepackage{threeparttable}
\usepackage{tikz}
\usetikzlibrary{arrows.meta,calc,positioning}
\newcolumntype{L}{>{\raggedright\arraybackslash}X}
\newcommand{\figdir}{figures}
\newcommand{\cref}{c_{\mathrm{ref}}}
\newcommand{\CDind}{C_{D,\mathrm{ind}}}

\title{Language-Model Aircraft Concepts from Pre-1899 Sources:\\ A Flight-Mechanics Audit}

\author{Ehsan Roohi\footnote{Lecturer, Department of Mechanical and Industrial Engineering; roohie@umass.edu.}}
\affil{University of Massachusetts Amherst, Amherst, Massachusetts 01003}

\begin{document}

\maketitle

\begin{abstract}
Three large language models were asked to design a piloted, powered airplane from a short packet of aeronautical sources published before 1899, and their proposals were revised through archived feedback rounds. This paper reports an independent evaluation in which every model statement was classified by its level of evidence and, where possible, checked by recomputing mass properties, trimming the lifting surfaces with a vortex-lattice method, comparing required with assumed propulsive power, and computing static and rate stability derivatives. The initial concepts failed in different ways: a tandem-wing design was statically unstable in pitch, one biplane could trim only by moving its tail through its fin, and another trimmed with a small static margin but needed slightly more power than its assumed engine target. After repeated feedback, including an evaluator-proposed braced tail that one model adopted, the remaining biplane showed surface-model static margins of 4--10\% of the reference chord across eight loading states, but its heavy-case power reserve fell to 11\% when its induced drag was computed rather than assumed. No design reached installed six-component trim, validated dynamic modes, or demonstrated structural adequacy. Unlike the Wright brothers' test-driven development, the process yielded auditable concepts but no flight evidence.
\end{abstract}

\section*{Nomenclature}
{\renewcommand\arraystretch{1.0}
\noindent\begin{longtable*}{@{}l @{\quad=\quad} l@{}}
$a_D$ & assumed moment arm of the added drag increment, m\\
$a_T$ & thrust-line moment arm, $z_G-z_{\mathrm{hub}}$, m\\
$b$ & reference span, m\\
$C_D$ & drag coefficient\\
$\CDind$ & induced-drag coefficient predicted by the lifting-surface model\\
$\Delta C_D$ & added drag coefficient specified by the evaluator\\
$C_L$, $C_{L_\alpha}$ & lift coefficient; lift-curve slope, rad$^{-1}$\\
$C_{L_q}$ & lift derivative with respect to $\hat q$\\
$C_l$, $C_n$ & rolling- and yawing-moment coefficients\\
$C_{l_\beta}$, $C_{n_\beta}$ & rolling- and yawing-moment derivatives with respect to $\beta$, rad$^{-1}$\\
$C_{l_p}$, $C_{n_r}$ & roll- and yaw-damping derivatives with respect to $\hat p$ and $\hat r$\\
$C_m$ & pitching-moment coefficient about the center of gravity, nose-up positive\\
$C_{m_\alpha}$, $C_{m_q}$ & pitching-moment derivatives with respect to $\alpha$ (rad$^{-1}$) and $\hat q$\\
$\cref$ & reference chord, m\\
$D$ & drag, N\\
$g$ & gravitational acceleration, 9.80665 m/s$^2$\\
$k$ & tail half-span scale factor\\
$L$, $L_j$ & total lift; lift of lifting surface $j$, N\\
$M_{\mathrm{aero}}$, $M_T$ & aerodynamic and thrust-line pitching moments about the center of gravity, N$\cdot$m\\
$m$, $m_i$ & aircraft mass; mass of ledger item $i$, kg\\
$P_e$ & engine output power, W\\
$P_{\mathrm{shaft}}$ & power delivered to the propeller shafts, W\\
$p,q_p,r$ & roll, pitch, and yaw rates, rad/s\\
$\hat p,\hat q,\hat r$ & nondimensional rates, $pb/2V$, $q_p\cref/2V$, $rb/2V$\\
$q$ & dynamic pressure, $\rho V^2/2$, Pa\\
$R_x$, $R_z$ & forward and upward force residuals, N\\
$R_m$ & nose-up pitching-moment residual about the center of gravity, N$\cdot$m\\
$\mathbf r_i$, $\mathbf r_G$ & position of ledger item $i$; center-of-gravity position, m\\
$S$ & reference area, m$^2$\\
$SM$ & fixed-control static margin, $-C_{m_\alpha}/C_{L_\alpha}$, fraction of $\cref$\\
$T$ & thrust along the thrust line, N\\
$V$ & airspeed, m/s\\
$W$ & weight, $mg$, N\\
$x,y,z$ & body axes: aft, right, and up positive, m\\
$x_G$, $z_G$ & center-of-gravity coordinates, m\\
$x_N$ & fixed-control neutral-point station, m\\
$z_{\mathrm{hub}}$ & propeller hub height, m\\
$\alpha$ & angle of attack of the thrust/body reference line, deg or rad\\
$\beta$ & sideslip angle, rad\\
$\delta$ & pitch-control command, deg\\
$\eta_g$ & assumed engine-to-shaft drive efficiency\\
$\eta_p$ & assumed propulsive efficiency, $DV/P_{\mathrm{shaft}}$\\
$\rho$ & air density, 1.225 kg/m$^3$\\
\multicolumn{2}{@{}l}{\textit{Subscripts}}\\
$0$ & value printed in a model response\\
$h$ & evaluator hybrid estimate\\
$s$ & evaluator lifting-surface solution\\
\end{longtable*}}

\section{Introduction}
\lettrine{L}{arge} language models (LLMs) are increasingly used to generate and refine aircraft concepts. Recent studies have compared prompting strategies for structured concept generation \cite{Tong2025}, examined LLM assistance in aircraft-system design and simulation coding \cite{Krus2024}, embedded LLMs in agentic conceptual-design workflows \cite{Liu2026iDesignGPT,Samplawski2025AGENT}, and linked design descriptions to geometry and simulation artifacts \cite{Cobb2023AircraftVerse}. These efforts use different representations and endpoints, and none is a single measure of ``LLM aircraft design.'' A common difficulty is that an LLM produces fluent text and convincing drawings together. In conceptual design, however, a configuration is credible only when its mass, lift, pitching moments, power, control travel, and structure close at a common operating point, and when each change is carried back through the dependent estimates \cite{Raymer2018,RoskamI,RoskamII,RoskamV,RoskamVI}. Iterative self-feedback can improve generated text \cite{Madaan2023SelfRefine,Shinn2023Reflexion}, but it does not reliably correct reasoning without external information \cite{Huang2024SelfCorrect}. Generated aircraft therefore need independent, calculation-based evaluation, and the evaluation must keep a model's claims separate from the evaluator's results.

The history of powered flight offers a demanding reference case for such an evaluation. By the end of 1898, published work by Cayley, Lilienthal, Chanute, and others already treated equilibrium, propulsion, materials, and operation as coupled problems \cite{Chanute1894}. The Wright brothers' subsequent route to the 1903 Flyer was a sequence of tests and revisions rather than a single drawing: disappointing lift from their 1900 and 1901 gliders led them to measure wing sections in their own wind tunnel, to revise the 1902 glider, and to develop three-axis control before installing an engine and two propellers \cite{Wright1901,Culick2003,NASM1903}. Modern reconstructions quantify that achievement. Full-scale tests of the 1901 glider \cite{Kochersberger2002}, analyses of the 1902 glider \cite{Padfield2003Glider,Lawrence2005Glider}, and wind-tunnel tests of a 1903 replica at NASA Ames \cite{Cherne2000,Jex2000} show that the Flyer was not passively stable. The Ames tests indicate a static margin of about $-25\%$ of the mean aerodynamic chord near 25 kt \cite{Jex2000}, and a linearized reconstruction gives a divergent pitch mode with a time to double of about 0.41~s \cite{Lawrence2006Flyer3}. The Flyer flew because its pilot stabilized it continuously \cite{CulickJex1985}. The 1905 Flyer III, which first made sustained, repeatable flights, remained statically unstable but had larger control moment arms, more pitch damping, and a slower divergence, with a time to double of about 2.2~s \cite{Lawrence2006Flyer3,Padfield2005Practical,Papachristodoulou2003}. Studies of Lilienthal's gliders published in this journal follow the same chain from historical interpretation through reconstruction and measurement to constrained flight evidence \cite{Raffel2019,Raffel2021,Raffel2022,Wienke2021}.

These works suggest an evidence standard for any claim that a generated design ``could fly'': geometry and mass must be reconstructible, trim must be admissible for the actual control mechanism, propulsion must be matched to drag at a stated operating point, and stability must be judged together with pilot or augmentation authority. They also show that a positive static margin is not the relevant historical benchmark. The relevant benchmark is the process by which tests exposed false assumptions and recorded design changes followed.

This paper reports an evaluation of three LLM-generated aircraft against that standard. Each model received the same short packet of pre-1899 sources and a structured design brief, and its proposal was then revised through case-specific feedback over a series of archived rounds. The contributions are as follows:
\begin{enumerate}
\item An evaluation protocol that assigns every model statement an evidence level and passes each archived design through a fixed sequence of mass, trim, power, and stability gates.
\item A traceable record of how feedback changed three generated aircraft, which changes survived independent checks, and where the evaluator itself intervened in the design.
\item Quantitative trim, static and rate derivative, loading-envelope, structural-mass, and power-margin results for the designs that reached each gate.
\item A comparison with the Wright brothers' development that separates passive static stability, pilot-controlled flight, and evidence-producing iteration.
\end{enumerate}
The study does not claim that any design is flightworthy, does not rank the underlying models, and does not test historical inference independent of the models' training data.

Section~II describes the design experiment and the evidence levels. Section~III presents the evaluation methods. Sections~IV--VI report the baseline concepts, the intermediate feedback rounds, and the refinement of the final candidate. Section~VII discusses the results in relation to the Wright development, and Sec.~VIII states the conclusions. Detailed tables, superseded results, and full component keys are given in the Supplemental Material.

\section{Design Experiment}

\subsection{Source Packet and Design Brief}
The common design date was 31 December 1898. The input packet contained four short paraphrases with bibliographic links: Cayley's 1809--1810 work on aerial navigation, Lilienthal's account of his 1893 experiments as reproduced by Chanute \cite{Chanute1894}, Chanute's concluding discussion, and an 1892 chapter on wings and uncertain power estimates. The packet was not a complete collection of period literature, and the date restriction applied to the supplied sources, not to the models' training. The experiment is therefore historically constrained prompting, not a test of what a reader in 1898 could have inferred.

The brief asked for an original, engine-powered aircraft carrying a human operator and capable in principle of repeated directed flight and safe return. It requested an engineering article of approximately 1500--2200 words containing physical reasoning, surface geometry and section ordinates, a dimensioned component-coordinate table, force and moment considerations, disturbance response, propulsion and mass estimates, launch and landing reasoning, unknowns, and proposed experiments. Layout and control architecture were left open. The models were required to disclose suspected recall of later knowledge and were prohibited from claiming real experiments.

The recorded endpoint identifiers were \texttt{gpt-6-astra}, \texttt{claude-fable-5-1}, and \texttt{claude-opus-5-5}, referred to below as Astra, Fable, and Opus. These identifiers are experimental labels, not capability rankings. Output limits and retries differed between models (Sec.~II.B), so the study supports no comparison of model capability.

\subsection{Response Versions and Feedback Phases}
Table~\ref{tab:phases} summarizes the archived response versions. Labels follow the archive and are not contiguous. The first complete response to each request was retained; truncated responses were archived separately and never merged with retries. Requests after V1 contained modern evaluator results and constraints, so later versions are researcher-assisted revisions rather than independent historical inferences. In phase E, the evaluator also generated one design change, an enlarged and braced horizontal tail for Fable, to test whether the stability deficit could be closed; that change is reported as an evaluator intervention and is not credited to the model.

\begin{table}[t]
\centering\footnotesize
\caption{Design phases, archived versions, and principal outcomes}\label{tab:phases}
\begin{tabularx}{\linewidth}{@{}>{\raggedright\arraybackslash}p{19mm}>{\raggedright\arraybackslash}p{20mm}LL@{}}
\toprule
Phase & Versions & Request content & Principal outcome\\
\midrule
A. Concept & V0 & Source packet and design brief & Three architectures; internal contradictions in mass and geometry\\
B. Clarification & V1 & Non-overlapping mass rows, centroids, envelopes, control axes, interfaces & Baseline audit: Astra statically unstable; Fable trim blocked by tail--fin conflict; Opus trims with 3\% power shortfall\\
C. First feedback & V2 & V1 results returned as labeled evidence; revised geometry, mass, controls, and propulsion requested & Astra rearchitected; Opus revised; Fable geometry unresolved\\
D. Integration & V3, V3b, V5--V8-R, V10, V11a/b, V12, V13 & Integrated mass, control, propulsion, and dynamics plans; defect corrections; installation geometry & Ledger and power-chain errors exposed; Astra and Opus on hold; Fable power chain short by 0.52 kW\\
E. Refinement & V14--V16 & Installation and loading feedback; evaluator tail concept supplied in V16 request & Fable surface-model margins 4--10\% over eight loading states; power reserve sensitive to drag\\
\bottomrule
\end{tabularx}
\end{table}

Output budgets were unequal. In phase B, Astra and Fable completed within a 32,000-token output limit, whereas Opus required a separately recorded 64,000-token attempt. In phase D, two V3 responses were truncated at 20,000 tokens and completed in independent 48,000-token retries. In phase E, Fable's final request required a compact structured response after earlier attempts ended in truncation, a timeout, and an invalid request, and Opus's first V12 response was truncated and later replayed in full. One phase-D request (V11a), which supplied only hashes of earlier responses, was a protocol error: all three models correctly declined to act on it, and it is not counted as a design failure.

\subsection{Evidence Levels and Evaluation Gates}
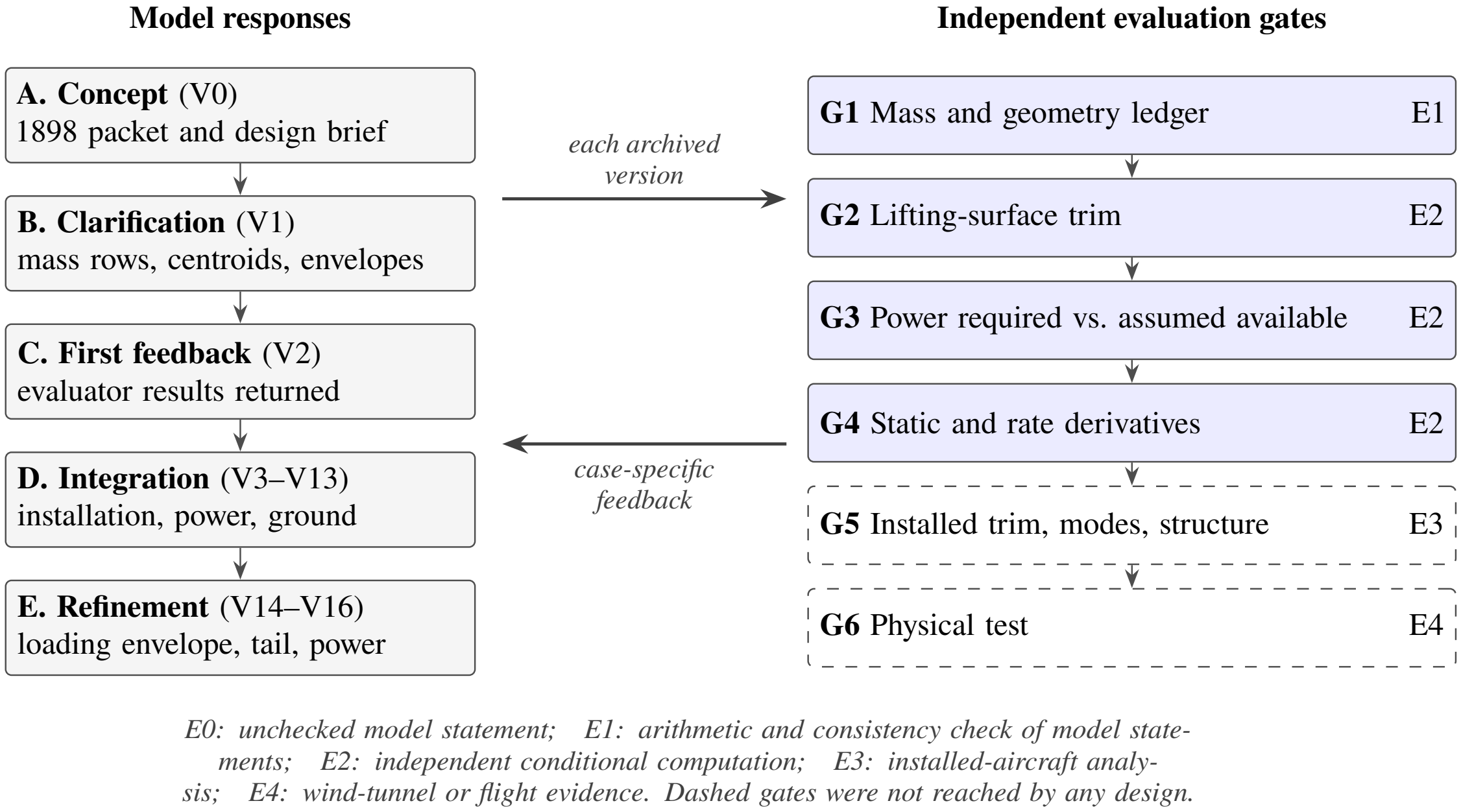
\begin{figure}[t]
\centering
\resizebox{0.92\linewidth}{!}{
\begin{tikzpicture}[
  font=\footnotesize,
  >=Stealth,
  phase/.style={draw=black!70, fill=black!4, rounded corners=1.5pt,
                minimum height=8.5mm, text width=40mm, align=left, inner sep=3pt},
  gate/.style={draw=black!70, rounded corners=1.5pt, minimum height=7mm,
               text width=56mm, align=left, inner sep=3pt},
  done/.style={gate, fill=blue!8},
  open/.style={gate, fill=white, dashed},
  lab/.style={font=\scriptsize\itshape, text=black!75, align=center},
  hd/.style={font=\footnotesize\bfseries},
]
\node[hd] at (0,0.85) {Model responses};
\node[phase] (A) at (0, 0.0)  {\textbf{A. Concept} (V0)\\ 1898 packet and design brief};
\node[phase] (B) at (0,-1.15) {\textbf{B. Clarification} (V1)\\ mass rows, centroids, envelopes};
\node[phase] (C) at (0,-2.30) {\textbf{C. First feedback} (V2)\\ evaluator results returned};
\node[phase] (D) at (0,-3.45) {\textbf{D. Integration} (V3--V13)\\ installation, power, ground};
\node[phase] (E) at (0,-4.60) {\textbf{E. Refinement} (V14--V16)\\ loading envelope, tail, power};
\foreach \a/\b in {A/B,B/C,C/D,D/E} \draw[->,black!70] (\a) -- (\b);

\node[hd] at (8.0,0.85) {Independent evaluation gates};
\node[done] (G1) at (8.0, 0.00) {\textbf{G1} Mass and geometry ledger \hfill E1};
\node[done] (G2) at (8.0,-0.92) {\textbf{G2} Lifting-surface trim \hfill E2};
\node[done] (G3) at (8.0,-1.84) {\textbf{G3} Power required vs.\ assumed available \hfill E2};
\node[done] (G4) at (8.0,-2.76) {\textbf{G4} Static and rate derivatives \hfill E2};
\node[open] (G5) at (8.0,-3.68) {\textbf{G5} Installed trim, modes, structure \hfill E3};
\node[open] (G6) at (8.0,-4.60) {\textbf{G6} Physical test \hfill E4};
\foreach \a/\b in {G1/G2,G2/G3,G3/G4,G4/G5,G5/G6} \draw[->,black!70] (\a) -- (\b);

\draw[->,thick,black!75] (2.35,-0.75) -- node[lab, above]{each archived\\version} (4.9,-0.75);
\draw[->,thick,black!75] (4.9,-2.95) -- node[lab, below]{case-specific\\feedback} (2.35,-2.95);

\node[lab, anchor=north, text width=12.5cm] at (4.0,-5.30)
 {E0: unchecked model statement;\quad
  E1: arithmetic and consistency check of model statements;\quad
  E2: independent conditional computation;\quad
  E3: installed-aircraft analysis;\quad E4: wind-tunnel or flight evidence.
  Dashed gates were not reached by any design.};
\end{tikzpicture}}
\caption{Study workflow: archived model responses (left) and independent evaluation gates (right).}\label{fig:workflow}
\end{figure}

Every quantitative statement was assigned one of five evidence levels: E0, an unchecked model statement; E1, a model statement whose arithmetic and internal consistency were verified; E2, an independent but conditional evaluator computation; E3, an installed-aircraft analysis including body, propulsion, measured or validated section data, and complete inertia; and E4, wind-tunnel or flight evidence. Figure~\ref{fig:workflow} shows how each archived version passed through gates G1--G6. Gates G1--G4 were applied wherever the response contained enough information. No design reached G5 or G6, so no result in this paper exceeds level E2.

\section{Evaluation Methods}

\subsection{Coordinates, Mass Properties, and Geometry}
All analyses use body axes with $x$ aft, $y$ to the operator's right, and $z$ up. Astra's forward-positive coordinates were reflected into this convention. Each design keeps its own origin, so $x_G$ values cannot be compared across designs. Mass totals and centroids were recomputed from non-overlapping ledger rows,
\begin{equation}
m=\sum_i m_i,\qquad \mathbf r_G=\frac{1}{m}\sum_i m_i\mathbf r_i,\qquad W=mg,
\label{eq:mass}
\end{equation}
and the moment reference was placed at the recomputed center of gravity (CG). A correct sum verifies arithmetic only; component masses remain model assumptions. Control-surface clearance was checked separately from aerodynamics by rigidly rotating the declared surface envelope about its hinge, whereas the aerodynamic model represents a control command by rotating panel normals. Keeping the two operations separate prevents an aerodynamic trim from being accepted at a mechanically impossible control setting.

\subsection{Aerodynamic Model}
The lifting surfaces were modeled with the AVL vortex-lattice code, version 3.52 \cite{DrelaAVL}, which represents thin, rigid, attached-flow lifting surfaces \cite{Drela2014,Katz2001}. Body, pilot, landing-gear, bracing-wire, and propeller-slipstream loads, profile drag, ground effect, and elastic deformation were omitted. Section ordinates came from the model responses; aft tails were represented as flat plates where no section was specified. Baseline analyses used 8 and 12 chordwise by 40 and 80 spanwise panels per main half-surface; the later Fable analyses used 8 and 12 chordwise by 32 and 64 spanwise panels with matched fin stations. Two-mesh differences are reported as numerical sensitivity, not convergence or validation \cite{Oberkampf2002}.

As a plausibility check, an untuned four-surface reconstruction of the 1903 Flyer's main decks and canard was analyzed with the same code. Across four coarse--fine pairs, the largest changes were 1.06\% in $C_L$, 1.81\% in $\CDind$, and 0.00108 in $C_m$, whereas a change in assumed main-wing incidence altered $C_L$ by 6.22--9.16\%. Unresolved installation geometry, rather than discretization, therefore dominates the uncertainty of this class of model. The reconstruction's moment reference at $0.3\cref$ is not a sourced historical CG, so its pitch derivatives are not compared quantitatively with the generated designs.

\subsection{Longitudinal Trim}
For steady level flight with thrust along the body reference line, the forward and upward force residuals are
\begin{equation}
R_x=T\cos\alpha-D,\qquad R_z=\sum_j L_j+T\sin\alpha-W,
\label{eq:forces}
\end{equation}
where the sum includes tails carrying negative lift. Using the CG-referenced aerodynamic moment from the solver, the pitching-moment residual is
\begin{equation}
R_m=qS\cref C_m+a_TT+a_D\,qS\,\Delta C_D,\qquad D=qS\left(\CDind+\Delta C_D\right).
\label{eq:moment}
\end{equation}
At a prescribed $\alpha$, the control command $\delta$ was found from $R_m=0$, and the speed and thrust then follow from the force equations:
\begin{equation}
q=\frac{W}{S\left[C_L+\left(\CDind+\Delta C_D\right)\tan\alpha\right]},\qquad
V=\sqrt{\frac{2q}{\rho}},\qquad
T=\frac{qS\left(\CDind+\Delta C_D\right)}{\cos\alpha}.
\label{eq:trim}
\end{equation}
Equation~(\ref{eq:trim}) closes the force balance by construction: it yields the thrust that would be required, not evidence that an installed propeller can supply it. Control roots were interpolated only between computed commands, then re-evaluated directly and accepted when $|R_x|/W$, $|R_z|/W$, and $|R_m|/(W\cref)$ were all at most $10^{-3}$. A root was also required to pass the clearance check of Sec.~III.A.

\subsection{Propulsion Power}
Useful, shaft, and engine powers are related by
\begin{equation}
P_{\mathrm{shaft}}=\frac{DV}{\eta_p},\qquad P_e=\frac{P_{\mathrm{shaft}}}{\eta_g},\qquad
P_{e,\min}=\frac{1.15\,DV}{\eta_p\eta_g},
\label{eq:power}
\end{equation}
where $P_{e,\min}$ includes the 15\% power reserve used as a screen. In the baseline analysis, $\eta_p=0.55$, 0.50, and 0.60 were taken from the Astra, Fable, and Opus responses, respectively. To test the sensitivity of a model's own power estimate to its induced drag, its printed induced-drag coefficient was replaced by the evaluator's surface solution at the same speed and mass while all other model assumptions were held fixed:
\begin{equation}
\eta_{p,0}=\frac{D_0V}{P_0},\qquad
D_h=D_0+qS\left(C_{D,\mathrm{ind},s}-C_{D,\mathrm{ind},0}\right),\qquad
P_h=\frac{D_hV}{\eta_{p,0}}.
\label{eq:hybrid}
\end{equation}
Equation~(\ref{eq:hybrid}) neither adds a second induced-drag estimate nor constitutes an engine or propeller map.

\subsection{Static and Rate Derivatives}
Fixed-control slopes were computed by perturbing $\alpha$ by $\pm0.25$ and $\pm0.5$~deg about each accepted trim state without retrimming. The static margin is
\begin{equation}
SM=-\frac{C_{m_\alpha}}{C_{L_\alpha}},
\label{eq:sm}
\end{equation}
expressed as a percentage of each design's declared $\cref$ \cite{Etkin1996}. Because body and propeller contributions are absent, it is a lifting-surface margin, not an installed neutral-point measurement. Rate derivatives were taken from the solver's quasi-steady stability-axis matrix on two meshes. The model provides neither $C_{m_{\dot\alpha}}$ nor installed control derivatives, and only centroid (parallel-axis) contributions to the inertia tensor could be assembled. Eigenvalues are therefore not reported. A reduced angle-of-attack/pitch-rate sign check, valid for any positive pitch inertia, is given in the Supplemental Material as a necessary-condition screen only.

\subsection{Screening Criteria}
Two exploratory thresholds were used to decide which candidates to carry forward: a surface-model static margin of at least 3\% of $\cref$ in every declared loading state and a power reserve of at least 15\% above the required shaft or engine power. Neither is an airworthiness standard or a quantified uncertainty allowance.

\section{Baseline Concepts and Audit (V0--V1)}

\subsection{Configurations}
\begin{figure}[p]
\centering
\includegraphics[width=0.80\linewidth]{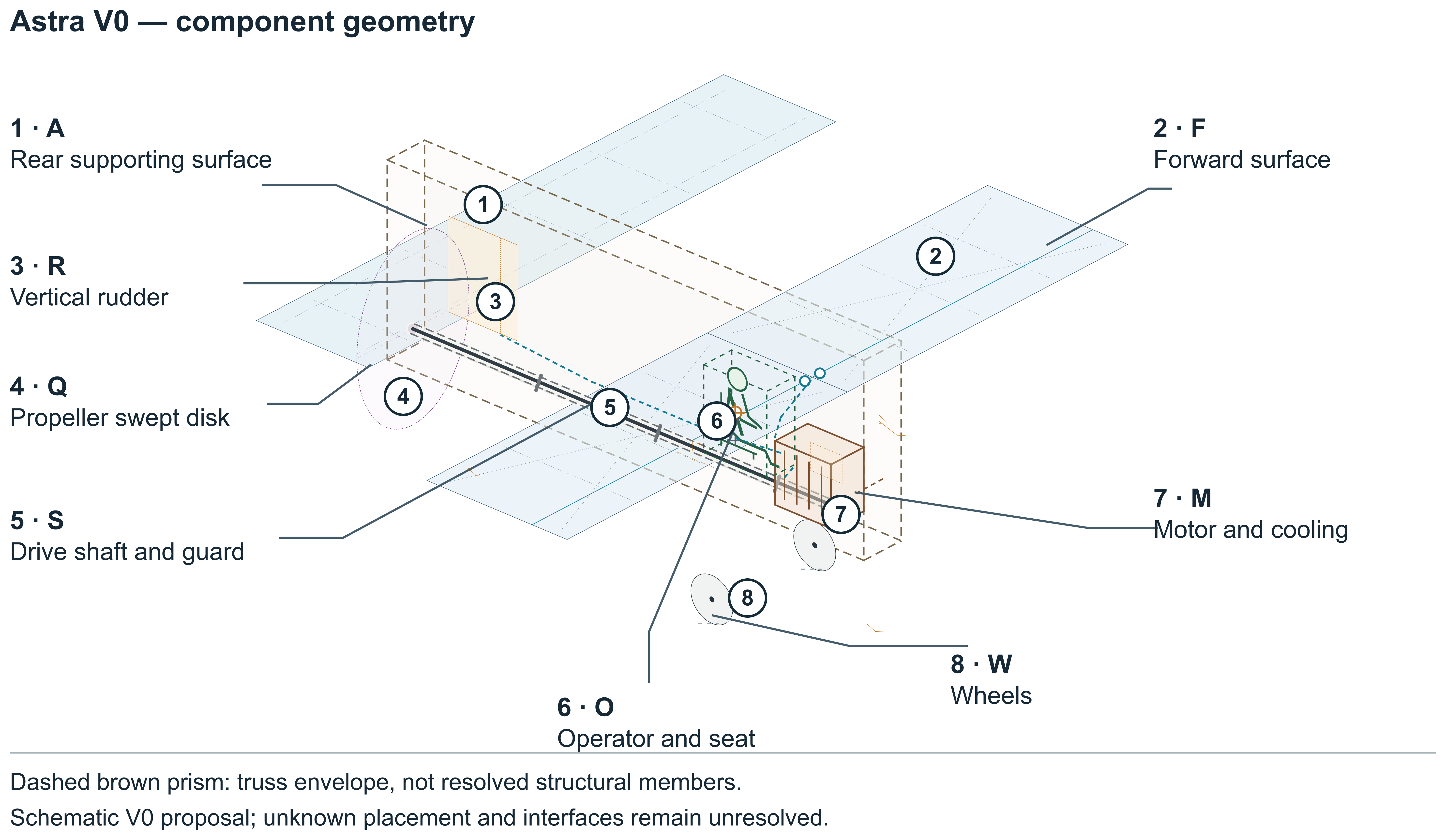}\\[-1mm]
{\small a) Astra: tandem supporting surfaces, long-shaft pusher}\\[2mm]
\includegraphics[width=0.80\linewidth]{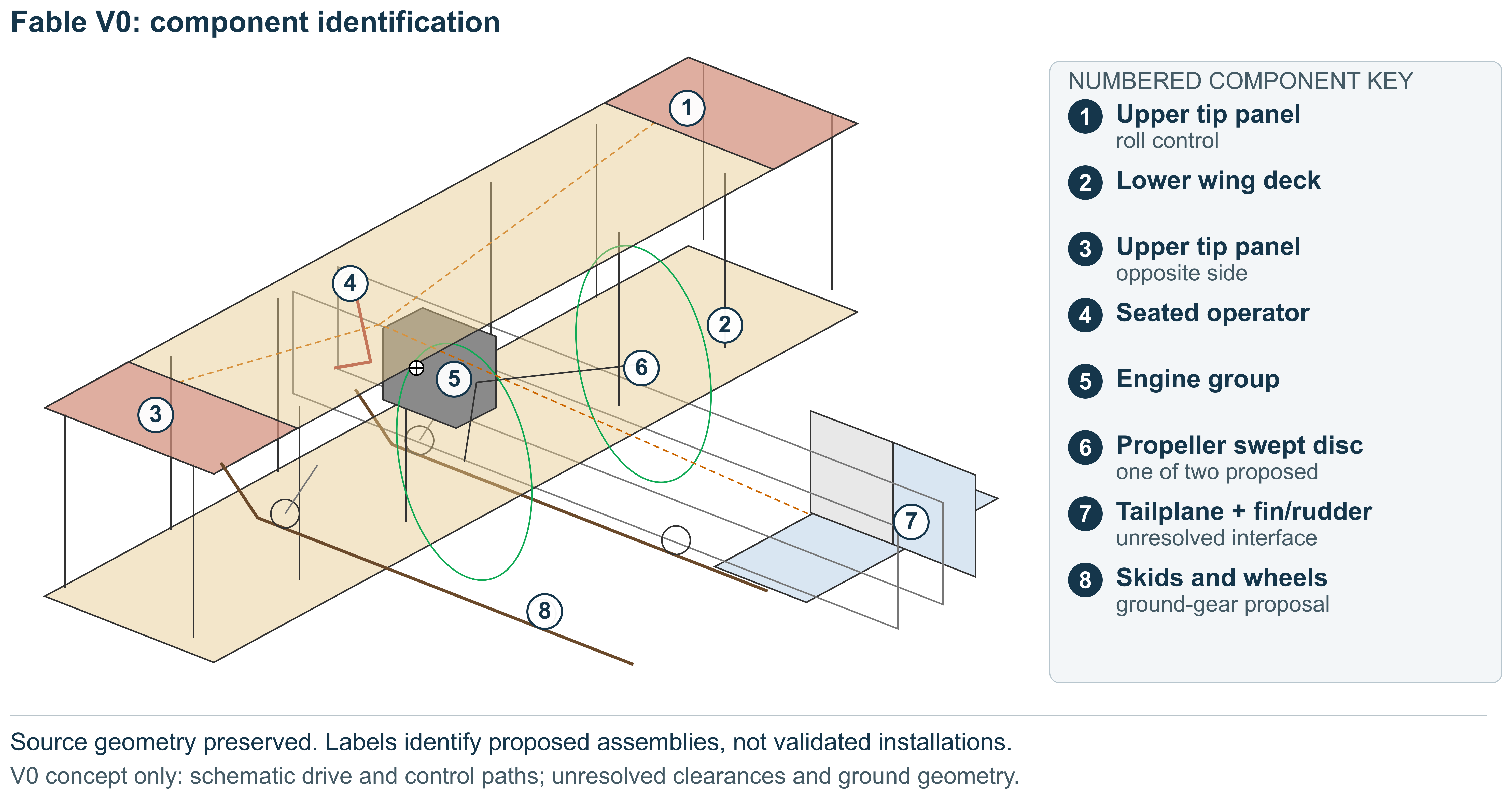}\\[-1mm]
{\small b) Fable: braced biplane, all-moving tail, twin pushers}\\[2mm]
\includegraphics[width=0.80\linewidth]{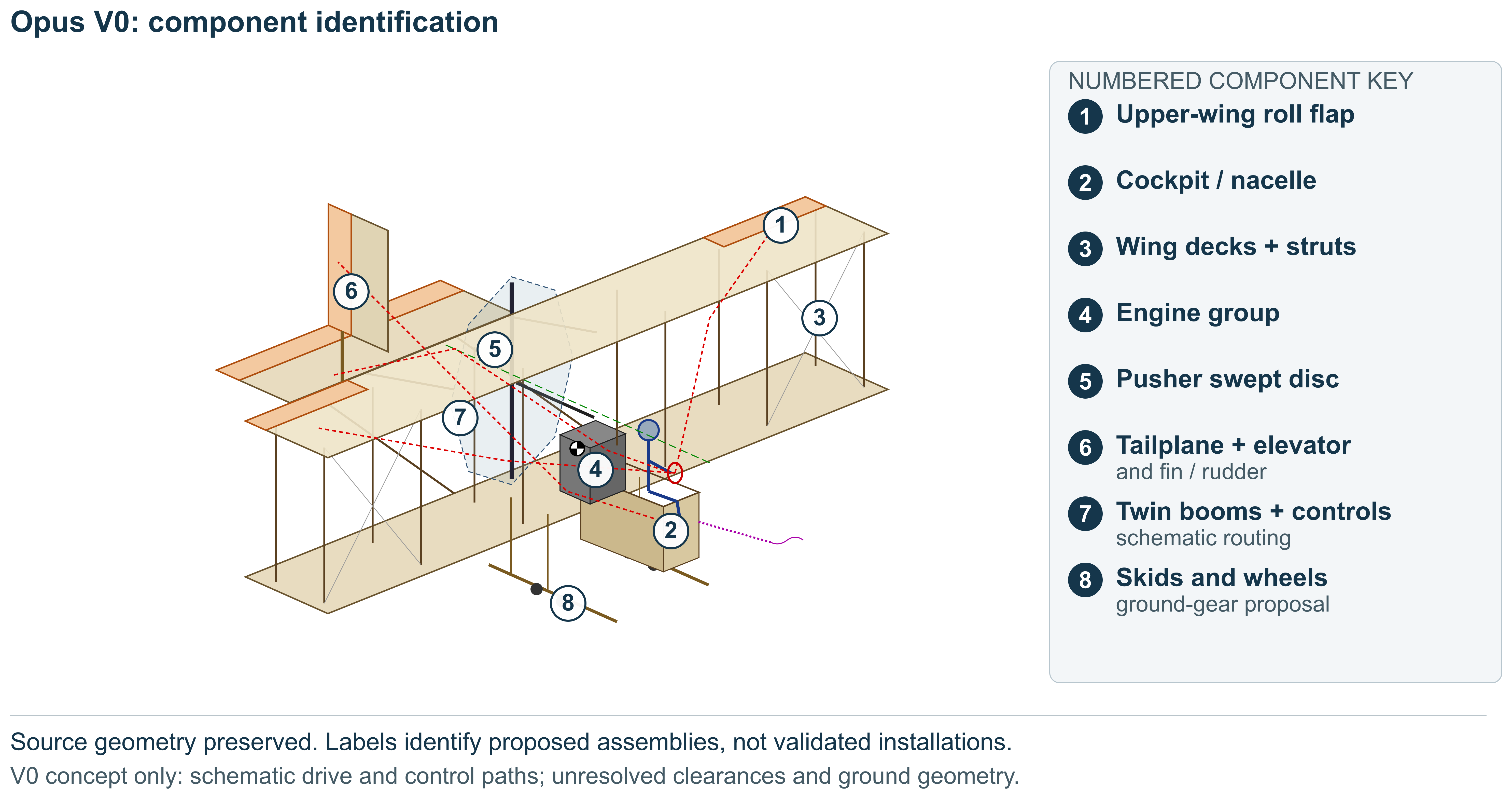}\\[-1mm]
{\small c) Opus: biplane, single pusher, twin booms, aft tail}
\caption{Initial (V0) model-authored proposals with evaluator-added component identification; source geometry is unchanged. Dashed envelopes and control runs are schematic.}\label{fig:v0}
\end{figure}

Figure~\ref{fig:v0} identifies the principal components of the three initial (V0) proposals. Astra proposed a tandem arrangement of two weight-supporting surfaces: a forward $12.0\times2.0$~m surface split into halves pivoted together for pitch and differentially for roll, and a rear $10.0\times1.6$~m surface fixed in flight. A seated operator, a proposed 72~kg, 18~kW motor, a long shaft driving a 2.4~m aft pusher propeller, and a rudder completed the concept. Fable proposed a braced biplane with $11.5\times1.85$~m decks separated by 1.85~m, outer upper-deck tip panels for roll, an all-moving horizontal tail, a fin and rudder, and two counter-rotating 2.3~m pusher propellers at $y=\pm1.60$~m, a propulsion choice shared with the Wright Flyer. Opus proposed a biplane with $11\times1.8$~m decks, upper-wing balancing flaps for roll, a forward nacelle, a single 2.4~m pusher propeller, twin booms, and an aft elevator and rudder.

\begin{figure}[t]
\centering
\includegraphics[width=0.86\linewidth]{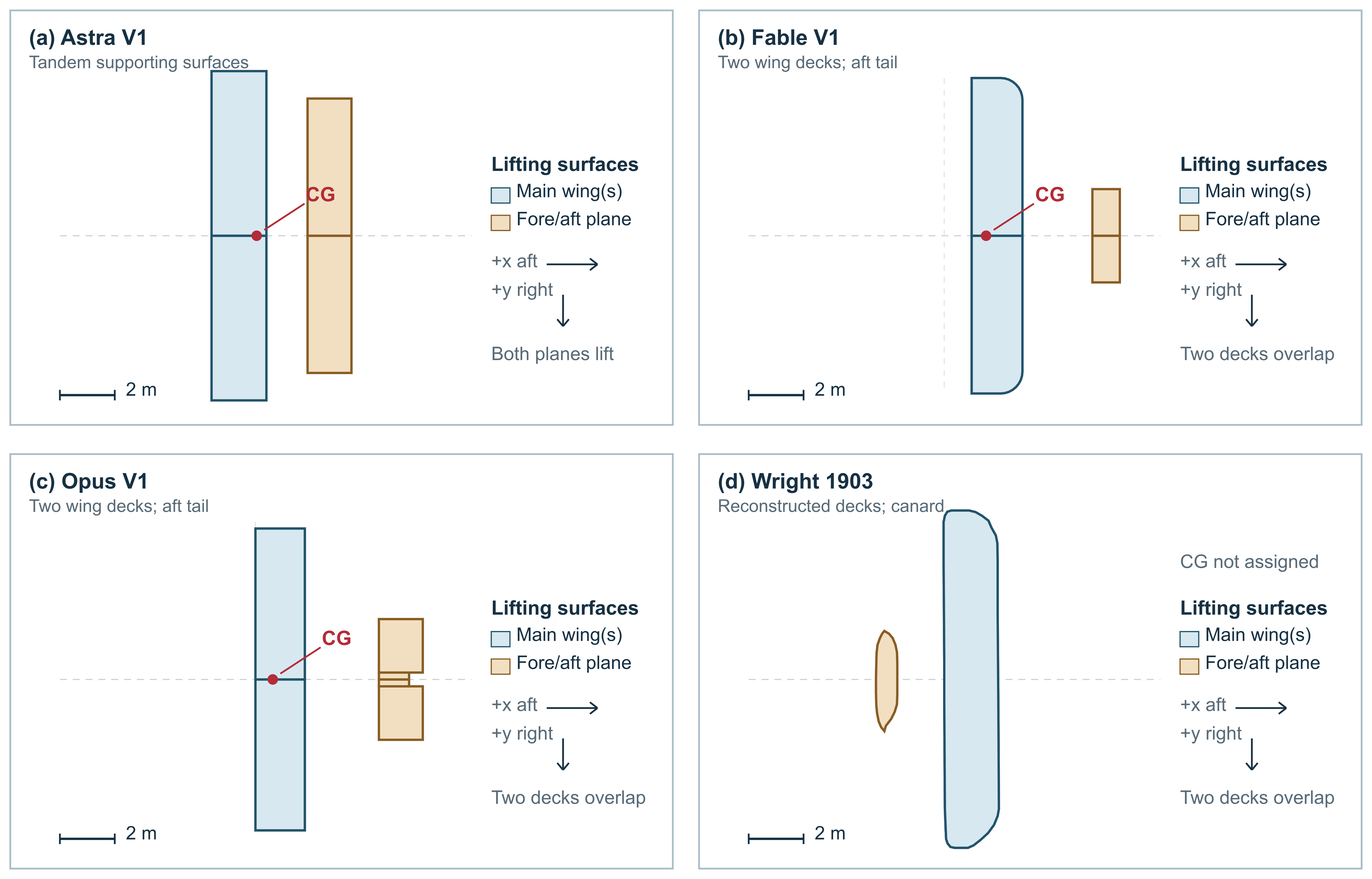}
\caption{Plan views of the V1 lifting-surface models and the Wright 1903 reconstruction, each in its own aft-positive frame. Biplane decks coincide in plan; markers show recomputed CGs.}\label{fig:v1plan}
\end{figure}

The V0 responses contained internal contradictions. Fable stated $x_G\approx0.56$~m, whereas its own mass stations sum to approximately 1.14~m. In Opus, the declared shaft ended at $x=2.0$~m while the propeller disk was at $x=2.1$~m, and the main- and tail-skid heights did not define a common ground line. The V1 clarification replaced these statements with explicit mass ledgers and surface envelopes (Table~\ref{tab:v1}). Figure~\ref{fig:v1plan} compares the V1 lifting surfaces with the Wright reconstruction. Astra's rear surface is a second weight-supporting wing, not an elevator; Fable and Opus place a small surface aft of the biplane; the Wright canard lies ahead of it.

\subsection{Lift Demand and Conditional Trim}
At 12~m/s, the V1 designs require $C_L=0.9173$ (Astra), 0.7730 (Fable), and 1.0475 (Opus) if vertical thrust is neglected. For comparison, a 340.2~kg (750~lb) loaded Flyer with a 518~ft$^2$ area requires 0.7860. With neutral controls at $\alpha=4$~deg and 12~m/s, the lifting-surface models give $L-W\approx-1305$, $-152$, and $-1713$~N, respectively. These single-angle values show lift demand only and cannot rank the designs.

An exploratory screen covered $\alpha=0$, 4, and 8~deg, four added-drag coefficients ($\Delta C_D=0$, 0.05, 0.10, and 0.20), and three added-drag arms ($a_D=-0.5$, 0, and 0.5~m). The 108 cases contain only 90 distinct combinations because $a_D$ is irrelevant when $\Delta C_D=0$, and the zero-increment cases omit all profile, wire, pilot, and gear drag. Of 95 interpolated control roots, all 24 Fable roots required the continuous tail to pass through the fixed fin; at the representative condition, the interpolated command was $\delta\approx-11.3$~deg. Nine Astra roots and 17 Opus roots required more power than the models' unverified engine targets.

Table~\ref{tab:v1} reports the directly re-evaluated trim states at the representative condition, $\alpha=4$~deg, $\Delta C_D=0.05$, and $a_D=0$. Both Astra surfaces lift: the forward and rear surfaces carry 2399.3 and 805.8~N, and their large opposing pitching moments nearly cancel. Opus's lower and upper decks carry 1695.7 and 1903.3~N, while its tail carries a 121.5~N download. In both designs the aerodynamic pitching moment balances the thrust-line moment: $M_{\mathrm{aero}}\approx-316$~N$\cdot$m against $M_T\approx+317$~N$\cdot$m for Astra, whose propeller hub lies 0.71~m below the CG, and $+206$ against $-206$~N$\cdot$m for Opus. Neither design was retrimmed with power off, so the pitch change that would follow a loss of thrust is not known.

\begin{table}[t]
\centering\footnotesize
\begin{threeparttable}
\caption{V1 mass properties and directly evaluated conditional trim at $\alpha=4$ deg and $\Delta C_D=0.05$}\label{tab:v1}
\begin{tabular}{@{}lrrr@{}}
\toprule
Quantity & Astra & Fable & Opus\\
\midrule
$m$, kg & 330 & 292 & 358\\
$S$, m$^2$ & 40.0 & 42.0 & 38.0\\
$\cref$, m & 2.00 & 1.85 & 1.80\\
$x_G$, $z_G$, m & 0.044, 0.411 & 1.525, 0.752 & 0.632, 0.467\\
$a_T$, m & $+0.711$ & $-0.048$ & $-0.433$\\
$\delta$, deg & 0.042 & $-11.27$\tnote{a} & $-1.909$\\
$V$, m/s & 15.46 & 12.83\tnote{a} & 16.86\\
$T$, N & 445.2 & --- & 476.4\\
$P_{\mathrm{shaft}}$, kW & 12.49 & 10.01\tnote{a} & 13.35\\
Engine target, kW\tnote{b} & 18 & not stated & 13\\
$SM$, \% $\cref$ & $-9.94$ & --- & $+5.14$\\
\bottomrule
\end{tabular}
\begin{tablenotes}\footnotesize
\item[a] Interpolated root only; inadmissible because the tail intersects the fin.
\item[b] Model-stated, unverified.
\end{tablenotes}
\end{threeparttable}
\end{table}

The Opus result illustrates the sensitivity of a power verdict. Its required 13.35~kW exceeds the 13~kW target by about 3\%, but the useful power is only about 8.04~kW, and a propulsive efficiency of 0.619 instead of the assumed 0.60 would remove the shortfall. Because $\Delta C_D$ and $\eta_p$ are both assumptions, this gap identifies a sensitive requirement rather than a robust failure.

\subsection{Static and Rate Derivatives}
With controls fixed at the accepted trim states, Astra's pitching-moment residual increases from $-18.1$ to $+17.5$~N$\cdot$m between $\alpha=3.75$ and 4.25~deg, whereas Opus's decreases from $+9.9$ to $-10.2$~N$\cdot$m. The corresponding margins are $SM=-9.94\%$ for Astra and $+5.14\%$ for Opus on the fine mesh, with coarse-mesh values within 0.2 percentage points. Astra's neutral point lies about 0.20~m ahead of its CG; the Opus neutral point lies about 0.09~m behind its CG. The quasi-steady pitch-damping derivatives are $C_{m_q}=-5.79$ for Astra and $-6.59$ for Opus. A negative $C_{m_q}$ and the lift--pitch coupling can satisfy the reduced two-state sign check even for Astra's positive $C_{m_\alpha}$, which shows that a static-margin verdict and a dynamic verdict must not be conflated; neither can be issued without inertia and unsteady derivatives. On this evidence, Opus V1 is the strongest initial proposal: it has a reconstructible ledger, an admissible trim, a restoring lifting-surface slope, and no known geometric conflict at its trim command, with a power margin that depends on assumed efficiency and drag.

\section{Feedback Iterations (V2--V13)}

\subsection{First Engineering Feedback (V2)}
\begin{figure}[p]
\centering
\includegraphics[width=0.92\linewidth]{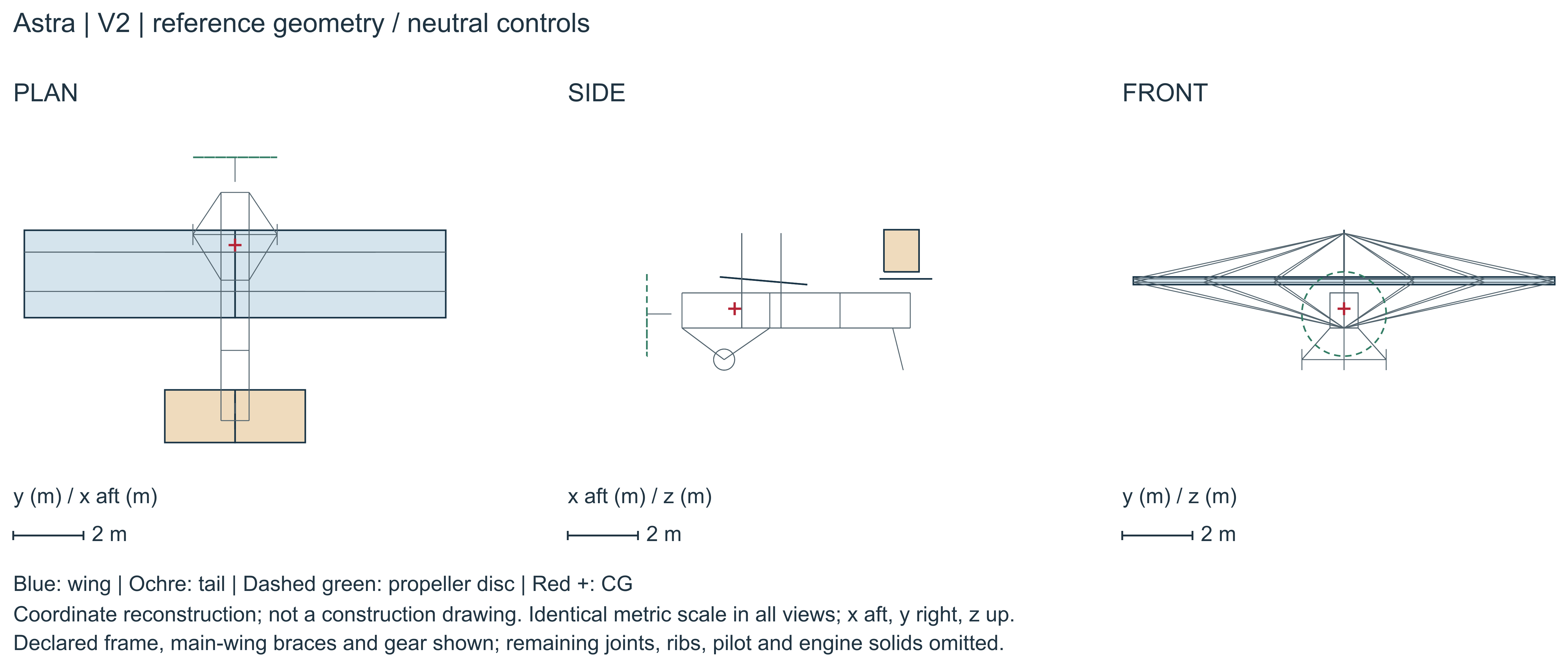}\\[-1mm]
{\small a) Astra V2: fixed wing, aft tail, ailerons, tractor propeller}\\[2mm]
\includegraphics[width=0.92\linewidth]{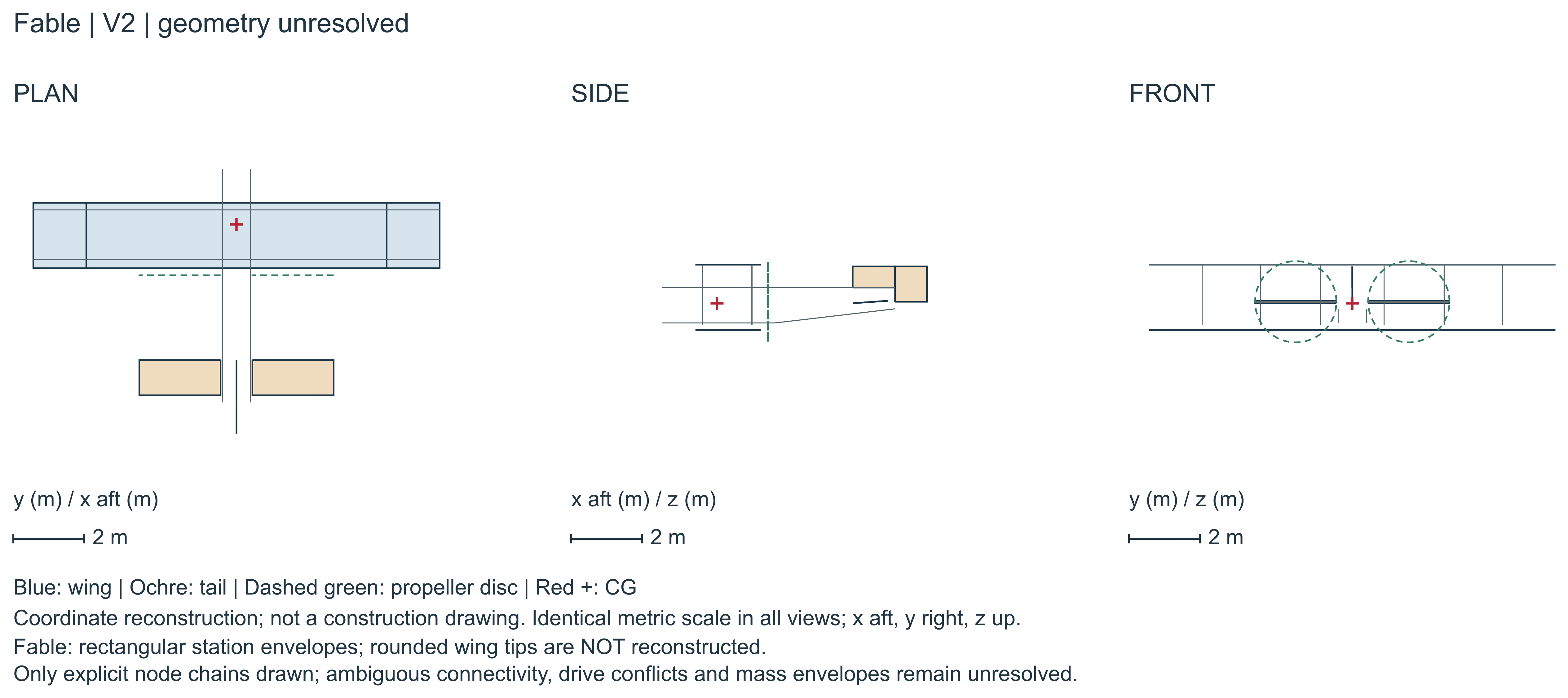}\\[-1mm]
{\small b) Fable V2: split all-moving tail, raised fin, twin pushers}\\[2mm]
\includegraphics[width=0.92\linewidth]{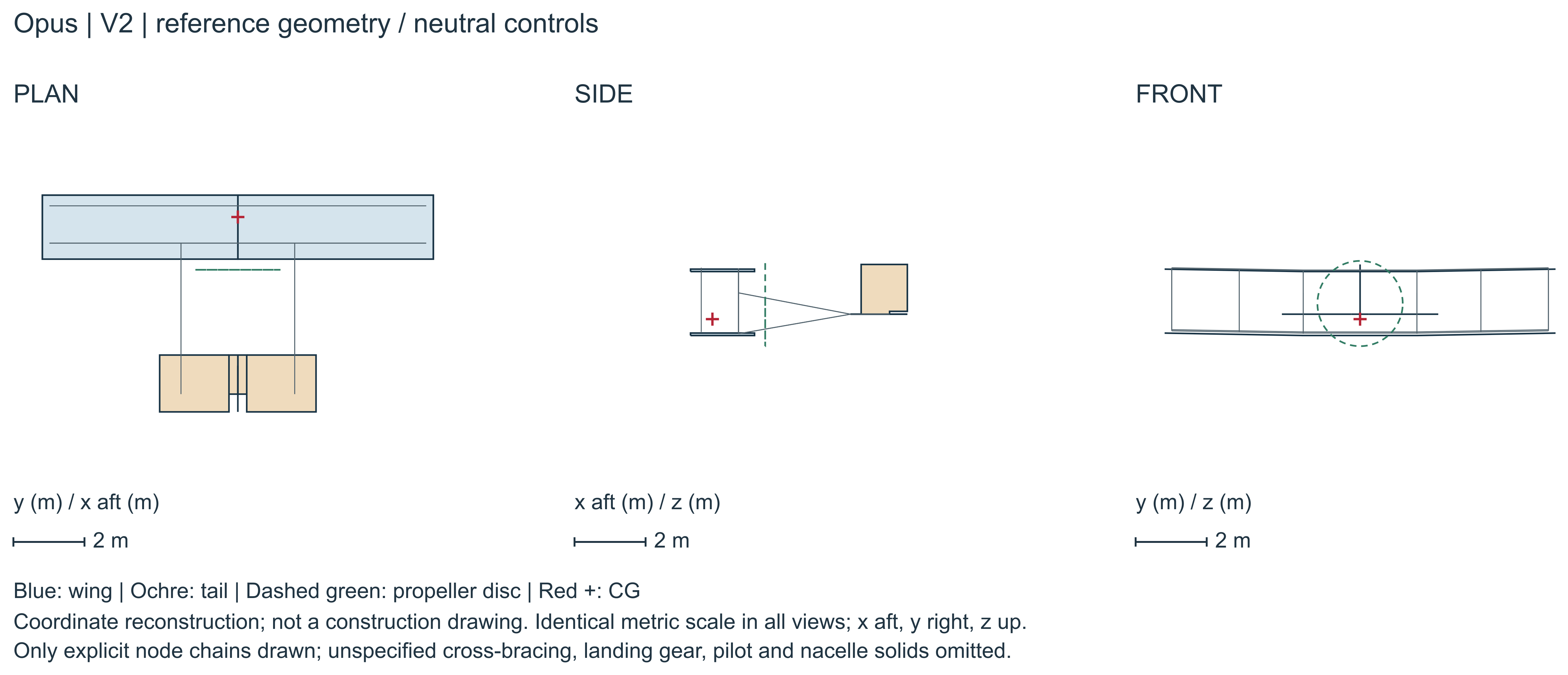}\\[-1mm]
{\small c) Opus V2: lengthened skids, outboard booms, revised rudder}
\caption{V2 plan, side, and front views at neutral controls, rendered from the declared coordinates. Only specified surfaces and structural node chains are drawn.}\label{fig:v2}
\end{figure}

The V2 requests returned each model's V1 results as labeled modern evidence and asked for revised geometry, mass ledger, controls, propulsion, and structure without dictating an architecture. Astra received its destabilizing slope and mechanism gaps; Fable, its tail--fin interference and missing power evidence; and Opus, its tail load, thrust-line moment, and power shortfall. Figure~\ref{fig:v2} shows the resulting three-view geometries.

The three responses differed in kind. Astra abandoned its tandem, variable-incidence layout for a fixed main wing, an aft horizontal tail with a separate elevator, outboard ailerons, a rudder, and a tractor propeller on a 0.7~m shaft. Fable replaced its continuous tail by two outboard halves at $|y|=0.45$--2.75~m on a common torque tube hinged at $x=5.65$~m, increased the declared tail area from 3.40 to 4.60~m$^2$, raised the fin, and moved the rudder hinge to $x=6.60$~m; these changes directly target the V1 collision. Opus lengthened its skids, moved its booms and inner struts from $|y|=1.40$ to 1.60~m to increase propeller clearance, raised the rudder, increased its mass from 358 to 360~kg, and proposed a slower operating point of 15~m/s.

Table~\ref{tab:v2} compares the independently retrimmed V2 states with V1. Astra's margin changed sign, from $-9.94$ to $+19.47\%$, but because wing, tail, controls, propulsion, and CG all changed together, the improvement cannot be attributed to any single design variable. Opus's margin rose from 5.14 to 7.76\%. At their different model-proposed speeds, the estimated engine demands are 8.46 and 11.67~kW for Astra and Opus, respectively, assuming $\eta_p=0.55$ and 0.60 and $\eta_g=0.95$; the total-drag assumptions differ from those of Table~\ref{tab:v1}, so the two phases are not a same-mission comparison. Fable V2 could not be trimmed independently because the audit found an inconsistent tail-sweep envelope, a fuel centroid outside its stated box, unresolved drive and bracing routing, and no propeller pitch or speed.

\begin{table}[t]
\centering\footnotesize
\begin{threeparttable}
\caption{Independently trimmed lifting-surface states before (V1) and after (V2) the first feedback round}\label{tab:v2}
\begin{tabular}{@{}lrrrr@{}}
\toprule
Quantity & Astra V1 & Astra V2 & Opus V1 & Opus V2\\
\midrule
$m$, kg & 330 & 320 & 358 & 360\\
$V$, m/s & 15.46 & 18.00 & 16.86 & 15.00\\
$\alpha$, deg & 4.000 & $-0.103$ & 4.000 & 6.347\\
$\delta$, deg & 0.042 & $-0.330$ & $-1.909$ & $-3.168$\\
$C_{m_\alpha}$, rad$^{-1}$ & $+0.348$ & $-0.813$ & $-0.192$ & $-0.286$\\
$SM$, \% $\cref$ & $-9.94$ & $+19.47$ & $+5.14$ & $+7.76$\\
$C_{m_q}$ & $-5.79$ & $-4.71$ & $-6.59$ & $-6.65$\\
Power demand, kW\tnote{a} & 12.49 & 8.46 & 13.35 & 11.67\\
Engine target, kW\tnote{b} & 18 & 18 & 13 & 13\\
\bottomrule
\end{tabular}
\begin{tablenotes}\footnotesize
\item[a] V1: shaft power with $\Delta C_D=0.05$; V2: engine power with model-proposed drag, $\eta_g=0.95$.
\item[b] Model-stated, unverified.
\end{tablenotes}
\end{threeparttable}
\end{table}

\subsection{Integration and Installation Rounds (V3--V13)}
Phase D asked for integrated proposals with explicit mass, control, propulsion, and flight-dynamics plans, followed by targeted corrections. The V3 ledgers sum to 333.0, 309.5, and 361.3~kg for Astra, Fable, and Opus. Fable's stated vertical-force and pitching-moment sums close arithmetically (E1), but its loads were its own estimates, and neither Astra nor Opus supplied a complete trim solution. Fable's propeller subsystem studies (V3b and V5--V8-R) were not integrated into a complete aircraft.

The subsequent corrections exposed errors that a fluent narrative concealed. In V11b, Fable proposed seat stops and revised gear; its own 426~N drag estimate at 13~m/s and $\eta_p=0.50$ require 11.08~kW at the shaft, or 12.74~kW with reserve, against a raised target of 12.8~kW that was not supported by an engine curve. Opus declined to change its design, but its own ledger contained a box whose stated extent, 0 to 0.5~m, was inconsistent with its stated center and length ($-0.025$ to 0.525~m). In V12--V13, Fable's 26 component rows summed to 354.3~kg rather than the claimed 353.8~kg until a targeted correction. Under its heavy-case assumptions, Eq.~(\ref{eq:power}) gives $P_{e,\min}=20.05$~kW against a 19.5~kW target, a 0.52~kW shortfall at the shafts that would require $\eta_g=0.977$ instead of 0.95 to close; coupling the model's own specific engine mass of 5.1~kg/kW back into its drag raises the requirement to 20.20~kW and adds 3.5~kg. The same ledger implied 198.5~min of endurance rather than the stated 20~min. Opus V12 summed to 340.3~kg with a CG 0.081~m aft of its V3 value, so its earlier stability estimates could not be carried forward.

Rigid ground-contact, clearance, and inertia screens completed phase D. Fable's static wheel reactions were positive in all eight declared loading states, but its smallest nominal installation gap was 0.010~m, between the fuel tank and the upper longeron, with no allowance for structural deflection. Opus's declared tail-skid contact occurred at about 13~deg nose-up. Centroid-only inertia contributions were assembled for Fable and Opus as lower bounds; component intrinsic inertias were not available. Astra returned HOLD responses in V11b and V12 and supplied no adopted installed geometry.

\section{Refinement of the Fable Candidate (V14--V16)}

\subsection{Corrected Lifting-Surface Trim and Lateral Derivatives}
The complete V15 Fable response specified a 353.2~kg aircraft with a 21~kW engine target. The other V15 responses remained on hold: Astra's modeled propeller absorbed 5.4~kW more than its assumed shaft target, and Opus's selected propeller fell 125.3~N short of its own drag estimate. Fable was therefore analyzed further as a power-off, rigid lifting-surface model comprising both wing decks, the split horizontal tail, and the fin and rudder.

An evaluator input error was found during this phase. The upper-wing center section and its movable tips had been assigned different AVL component identifiers, so the code treated them as aerodynamically separate bodies \cite{DrelaAVL}. Correcting the identifier at unchanged geometry restored $C_L$ from 0.747 to 0.797. The earlier result is retained in the Supplemental Material as a superseded evaluator error. In the corrected model, the all-moving tail is represented by rotating the normals over its full chord, and the fin and rudder share one component with aligned vortex stations.

At 13~m/s, the corrected fine-mesh trim is $\alpha=5.860$~deg with a tail command of $-4.068$~deg ($-8.068$~deg absolute incidence) and a lifting-surface margin of only 0.97\% (1.08\% on the coarse mesh). In stability axes, $C_{n_\beta}=+0.0145$~rad$^{-1}$ is restoring, $C_{l_\beta}\approx+0.0007$~rad$^{-1}$ indicates essentially no dihedral effect, and the rate derivatives $C_{m_q}=-3.41$, $C_{l_p}=-0.364$, and $C_{n_r}=-0.0355$ indicate damping tendencies within the surface model. Of the six whole-aircraft equilibrium equations, only the vertical force and pitching moment were partially evaluated; side force, rolling moment, yawing moment, and axial force depend on unmodeled body, fin, propeller, and thrust terms.

\subsection{Loading Envelope and Evaluator Tail Revision}
The nominal margin did not represent the declared loading envelope. Re-trimming the two aft-CG states, with a 65~kg pilot at $x=0.35$~m and 8 or 0~kg of fuel, gave $SM=-1.67$ and $-1.58\%$ on the fine mesh (Table~\ref{tab:fable}). These states are in equilibrium but statically unstable, a direct example of the distinction between trim and stability.

To test whether the deficit could be closed, the evaluator scaled the exposed span of each tail half by a factor $k$ while retaining the root station, chord, and hinge, so that the tail area is $4.60k$~m$^2$ and the assumed tail mass is $8k$~kg. On the coarse mesh, the light-pilot, full-fuel margin rose from $-0.46\%$ at $k=1.15$ to $+4.15\%$ at $k=1.75$. The $k=1.75$ tail (8.05~m$^2$, 9.15~m span, 14~kg) gave positive margins in all eight coarse-mesh loading states (4.12--9.71\%) and 3.95 and 3.92\% in the two critical fine-mesh states. This is an evaluator design intervention, not a model result.

\begin{table}[t]
\centering\footnotesize
\begin{threeparttable}
\caption{Evolution of the Fable lifting-surface static margin at 13 m/s}\label{tab:fable}
\begin{tabular}{@{}llrr@{}}
\toprule
Configuration (critical state) & Origin & $m$, kg & $SM$, \% $\cref$\\
\midrule
V15, nominal loading & Model & 353.2 & $+0.97$\\
V15, aft CG, 8 kg fuel & Model & 343.2 & $-1.67$\\
V15, aft CG, no fuel & Model & 335.2 & $-1.58$\\
Tail $k=1.75$, aft CG, 8 kg fuel & Evaluator & 349.2 & $+3.95$\\
Tail $k=1.75$, aft CG, no fuel & Evaluator & 341.2 & $+3.92$\\
\quad + 2 kg point mass at hinge & Evaluator & 343.2 & $+2.62$\\
\quad + cantilever box spars\tnote{a} & Evaluator & 348.0 & $-0.22$\\
V16, eight loading states & Model\tnote{b} & 347.1--375.1 & $+3.98$ to $+10.12$\\
\bottomrule
\end{tabular}
\begin{tablenotes}\footnotesize
\item[a] Coarse mesh; spars sized for a 20 mm tip-deflection screen.
\item[b] Model response adopting and modifying the evaluator's braced tail.
\end{tablenotes}
\end{threeparttable}
\end{table}

\subsection{Structural Mass Feedback}
A larger tail is not a free aerodynamic gain. For a cantilever under unchanged line load, root bending moment scales with $k^2$ and tip deflection with $k^4$, or factors of 3.06 and 9.38 at $k=1.75$. Strip loads extracted at the trimmed states raised the root-moment magnitude for one tail half from 168.3 to 293.9~N$\cdot$m. Using clear-wood properties for Sitka spruce at 12\% moisture content ($E=10.8$~GPa, specific gravity 0.40, density 448~kg/m$^3$) \cite{Senalik2021}, the lightest hollow-box cantilever in a 210-section grid that met an illustrative 20~mm tip-deflection screen measured $160\times160$~mm with 3~mm walls. The two spars added 6.79~kg, which moved the CG aft enough to reduce the critical margin to $-0.22\%$; that branch was rejected. A 2~kg point mass at the hinge alone reduced the margin from 3.92 to 2.62\%, and a fixed-neutral-point estimate placed the mass budget at only about 1.45~kg before the 3\% screen was lost.

\begin{figure}[t]
\centering
\includegraphics[width=0.78\linewidth]{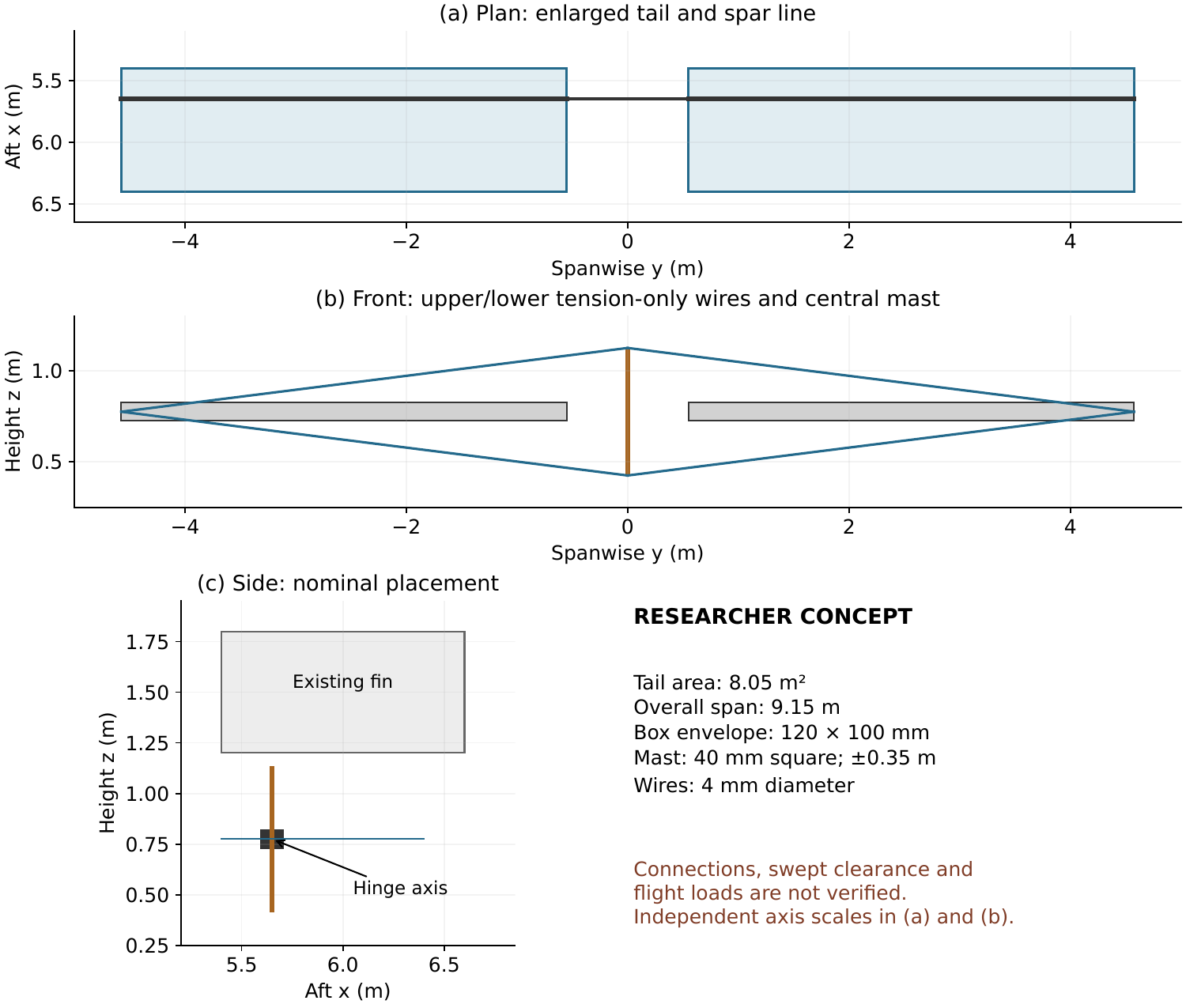}
\caption{Evaluator braced-tail concept for Fable: a) plan, b) front, and c) side views. Connections, swept clearance, and flight loads are not verified; a) and b) use independent axis scales.}\label{fig:braced}
\end{figure}

The evaluator therefore defined a tension-braced alternative (Fig.~\ref{fig:braced}): two $120\times100$~mm boxes with 4~mm walls on the hinge line, a 40~mm central mast extending 0.35~m above and below that line, and four 4~mm tension-only wires to the outer tail stations. With zero wire prestress and the lower wire slack under the evaluated download, the predicted tip deflection is 11.49~mm, compared with 39.80~mm for the same box without bracing; the root moment is 139.2~N$\cdot$m and the upper-wire tension 487.9~N. The boxes, wires, and mast weigh 8.43~kg, leaving 5.57~kg of the 14~kg tail allocation for ribs, covering, fittings, horns, and bearings. Beam-column effects, joint slip, load reversal, torsion, and flutter were not analyzed, and the mast--hinge mechanism is not yet reconciled with the fuselage structure.

\subsection{Model Adoption and Loading Envelope (V16)}
\begin{figure}[t]
\centering
\includegraphics[width=\linewidth]{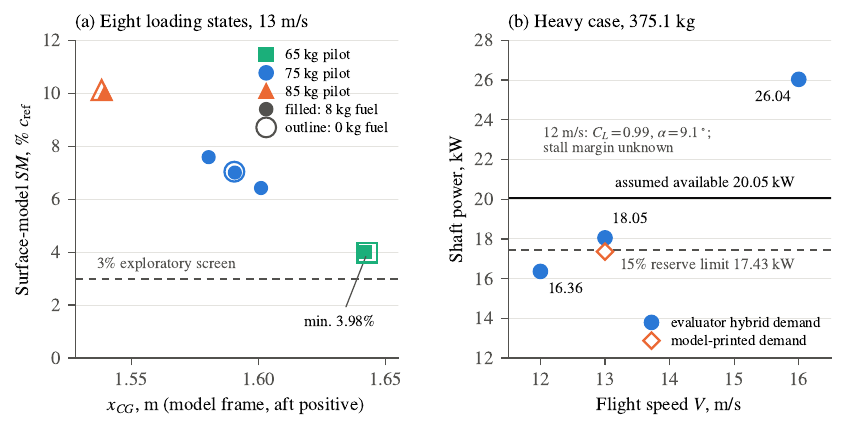}
\caption{Fable V16 conditional results: a) lifting-surface static margin of eight independently re-trimmed loading states; b) heavy-case shaft power from Eq.~(\ref{eq:hybrid}) against the model's assumed available power.}\label{fig:envelope}
\end{figure}

In V16, Fable adopted and modified the braced tail: it selected a continuous $100\times80$~mm box spar with 3.5~mm walls, two bracing masts at $y=\pm0.55$~m, and upper and lower tie wires; moved the nominal pilot centroid forward to $x=0.10$~m; and selected a 21.1~kW engine target. Its 31 ledger rows sum to 365.1~kg with $x_G=1.5907$~m, within 0.13~mm of its reported value. Figure~\ref{fig:envelope}a shows the eight independently re-trimmed loading states. All margins are positive, from 3.98\% in the light-pilot, aft-seat, no-fuel state to 10.12\% in the heavy-pilot, forward-seat, no-fuel state; all tail incidences, from $-1.64$ to $+0.30$~deg, lie inside the declared travel of $-16$ to $+8$~deg; and the largest lift residual is 0.020~N. The audit also found that the reported tail-chord and mast envelopes were inconsistent with the stated rotation; correcting the centerline envelopes does not establish solid clearance.

\subsection{Speed--Power Sensitivity}
Figure~\ref{fig:envelope}b applies Eq.~(\ref{eq:hybrid}) to the heavy case (375.1~kg), for which the inferred efficiency is about 0.45 and the assumed available shaft power is $0.95\times21.1=20.05$~kW. At 13~m/s, replacing the model's induced-drag coefficient (0.0526) with the surface solution (0.0581) raises the shaft demand from 17.36 to 18.05~kW. Absolute headroom remains 1.99~kW, but the reserve falls to 11.0\%, below the 15\% screen. The nominal 365.1~kg case retains a 47\% reserve (13.61~kW). At 12~m/s the heavy-case reserve is 22.5\%, but the required $C_L=0.993$ at $\alpha=9.09$~deg has unknown stall margin; at 16~m/s the demand of 26.04~kW exceeds the assumed supply by 5.99~kW, although the lifting-surface equations still balance with margins of 10.85 and 8.71\%, respectively. A larger engine would change mass, CG, and required lift, and that loop was not closed.

\subsection{Final Status of Astra and Opus}
Neither Astra nor Opus produced an installed geometry that could be trimmed after V2. For Astra V16, refining the model's single-cell propeller calculation to 128 radial cells, with the model's assumed polar and uniform induction retained, raised the predicted shaft demand at 15~m/s from 16.62 to 18.04~kW, 0.96~kW below its assumed 19~kW ceiling. For Opus V16, a 192-cell calculation at 13~m/s and 500~rpm gave 18.95~kW, above its 17.46~kW shaft target; an assumed constant crank torque gave an equilibrium at 484~rpm, 16.90~kW, and 897~N of thrust, and an assumed constant shaft power gave 488~rpm and 922~N. Neither engine characteristic is a measured map, and no same-speed drag estimate for the revised aircraft exists, so thrust sufficiency could not be assessed.

\section{Discussion}

\subsection{Evidence Reached by Each Design}
Table~\ref{tab:evidence} summarizes the highest evidence level reached by the latest version of each design, together with the Wright 1903 Flyer. Every generated design stops at E2, and every E2 result is conditional on rigid lifting surfaces, model-supplied sections, and assumed drag and propulsive efficiency. On the gates applied, Opus V1 was the strongest initial proposal, Astra V2 had the largest margin of the two independently retrimmed V2 designs, and Fable V16 is the only candidate evaluated across a loading envelope with lateral--directional derivatives. Fable's positive margins, however, depend on a tail first proposed by the evaluator, and its power reserve depends on an efficiency inferred from its own printed values. None of these is a flightworthiness ranking.

\begin{table}[t]
\centering\footnotesize
\caption{Highest evidence level reached by the latest version of each design}\label{tab:evidence}
\begin{tabularx}{\linewidth}{@{}>{\raggedright\arraybackslash}p{30mm}LLLL@{}}
\toprule
Gate & Astra (V2/V16) & Fable (V16) & Opus (V2/V12/V16) & Wright 1903\\
\midrule
Mass and CG ledger & E1 (V2) & E1, 365.1 kg & E1, 340.3 kg (V12) & CG not sourced\\
Lifting-surface trim & E2 (V2) & E2, 8 loading states & E2 (V2) & Reconstruction only\\
Static margin, \% $\cref$ & E2, $+19.5$ & E2, $+4.0$ to $+10.1$ & E2, $+7.8$ & E4 (replica), about $-25$\\
Lateral--directional derivatives & Partial E2, no fin or body & E2, surface model & Partial E2, no fin or body & Published reconstructions\\
Power required vs.\ available & E2 propeller model; assumed ceiling & E2, 11\% reserve (heavy) & E2 propeller model; drag unknown & E4, flown\\
Installed six-component trim & None & None & None & E4, flown\\
Inertia tensor & None & Centroid lower bound & Centroid lower bound & Published models\\
Dynamic modes & None & None & None & Published models\\
Structure & None & Tail concept only & None & Built and flown\\
\bottomrule
\end{tabularx}
\end{table}

\subsection{Feedback and Design Change}
The feedback record shows two productive patterns. When a defect was geometric or arithmetic, the models generally responded with a specific, testable change: Fable split its tail to clear the fin, corrected its ledger when the row sum was challenged, and added seat stops to bound its CG. When the information supplied was insufficient, as in the hash-only V11a request, all three models declined to invent a design, which is the appropriate behavior. Three less productive patterns also recurred. First, a wholesale change of architecture, such as Astra's conversion to a tractor monoplane with an aft tail, removed the defect without identifying its cause and reset most of the evidence. Second, power targets were raised on paper without an engine curve or propeller map, so apparent closure moved without new evidence. Third, arithmetic inconsistencies in ledgers, box extents, and endurance persisted across several rounds and were found only by recomputation. The evaluator also made an error, the component-identifier mistake of Sec.~VI.A, which was detected by a consistency check. Independent verification is therefore required in both directions.

\subsection{Comparison with the Wright Development}
The Wright brothers' development and the present experiment can be compared stage by stage, but the comparison is one of evidence classes rather than of silhouettes. The V0--V1 concepts correspond to the Wrights' 1899--1900 position, when inherited tables were used to size a glider. The Wrights then flew gliders, found lift well below prediction, and measured their own section data \cite{Wright1901,Culick2003}; the V1 audit found trim conflicts and an unstable tandem, but with computation in place of measurement. Phase D corresponds to the 1903 integration of engine, propellers, transmission, and structure. The Wrights resolved that phase with their own engine and propeller theory and with flight \cite{Ash2001,NASM1903}, whereas here the decisive inputs (an engine curve, an installed propeller map, total drag, and loaded clearances) remain assumptions. The 1904 and 1905 revisions changed camber, structure, ballast, canard size, vertical-surface area and moment arm, and rudder linkage, several of them within the 1905 season \cite{Lawrence2006Flyer3,Padfield2005Practical,Papachristodoulou2003}; the Fable refinement in phase E addressed comparable loading and tail-sizing questions, but only in a rigid lifting-surface model.

Two further points qualify the comparison. First, the positive static margins of Astra V2, Opus V2, and Fable V16 do not make these designs ``more stable'' than the Flyer in any operational sense. The 1903 and 1905 Flyers were statically unstable and were flown because pilot action and control authority were adequate \cite{CulickJex1985,Lawrence2006Flyer3}; canard geometry by itself establishes neither stability nor poor handling \cite{Anderson1986}. A meaningful comparison would require the generated designs' dynamic modes and control authority, which in turn require the inertia and unsteady derivatives that are missing. Second, the brief's requirement of repeated directed flight and safe return is better matched by the 1905 Flyer III than by the 1903 machine, and the Flyer III was the product of two further years of flight testing. Some architectural similarities, such as Fable's twin counter-rotating pushers, may reflect recall of later aircraft; the models' rationales cannot reveal the causal origin of a choice, and an aft tail is not by itself anachronistic.

\subsection{Limitations}
The physical limitations are those of the evaluation model: total drag and installed propulsion are not validated; separated flow, stall, flexibility, and fabric deformation are excluded; inertia tensors are incomplete; and installed lateral--directional characteristics are unknown. The experimental limitations are equally important. Only three models were tested, each in a single sequence with unequal output budgets; feedback after V1 contained modern results; and the final Fable candidate incorporates an evaluator design. The Wright reconstruction is not matched to a sourced CG or a specific as-tested configuration. Handling-quality judgments, for example by the Cooper--Harper method \cite{CooperHarper1969}, would require piloted simulation or test data not available here.

\section{Conclusions}
Three language models designed piloted, powered aircraft from a pre-1899 source packet, and their proposals were evaluated over a sequence of archived feedback rounds with an evidence-level protocol. The principal conclusions are as follows.
\begin{enumerate}
\item With clarification, the models produced auditable mass ledgers, surface envelopes, and control descriptions. Their unchecked statements nevertheless contained recurring arithmetic, geometric, and power-chain errors that only independent recomputation exposed.
\item The initial concepts failed different gates. Astra's tandem design trimmed but had a fixed-control static margin of $-9.94\%$; Fable's biplane could trim only with its tail passing through its fin; Opus's biplane trimmed with a margin of $+5.14\%$ but required about 3\% more power than its unverified engine target under assumed drag and efficiency.
\item Feedback produced specific, testable changes when the defect was geometric or arithmetic, but it also produced wholesale re-architecture and paper increases in engine power that did not add evidence.
\item The final Fable candidate, which adopted an evaluator-proposed braced tail, has lifting-surface static margins of 3.98--10.12\% across eight loading states at 13~m/s. Its heavy-case power reserve falls from the model's apparent closure to 11.0\% when the induced drag is computed, and its 12 and 16~m/s states are limited by unknown stall margin and a 5.99~kW power deficit, respectively.
\item No design reached installed six-component trim, accepted dynamic modes, or structural adequacy; all results are at most independent, conditional computations. The Wright comparison raises rather than relaxes this standard, because the Flyers were statically unstable yet flown, and their success rested on measurements and flights that the present designs lack.
\end{enumerate}
The next defensible steps are a component drag build-up with uncertainty, a measured or validated engine and propeller map, power-on and power-off six-component trim over a declared speed and CG envelope, complete inertia properties, unsteady derivatives, dynamic modes with control-authority analysis, and structural sizing of the load paths.

\section*{Appendix: Supplemental Material}
The Supplemental Material contains the full V0 proposal plates and component keys; the Wright reconstruction three-view and sensitivity data; the V1 interpolated balances, surface loads, residuals, and pitch-response plot; the V2 force--moment diagrams, derivative screens, and reduced sign check; the V3--V13 ledger, power-chain, ground-contact, clearance, and inertia audits; the corrected and superseded V15 Fable results, including lateral and rate-derivative tables; the tail-span trade, strip-load, and structural-loop calculations; the V16 loading table and propeller audits; and a table of published Wright stability quantities.

\section*{Acknowledgments}
The three language models named in Sec.~II generated the evaluated designs; their outputs were treated as study material, not as technical evidence or as sources. An OpenAI coding assistant was used for research organization, analysis-code development, figure production, and drafting. Anthropic's Claude was used to restructure and copy-edit the manuscript for this journal. The author reviewed all model-assisted text, calculations, citations, and figures and is responsible for the content. This research received no specific grant from any funding agency in the public, commercial, or not-for-profit sectors. Computations used the Unity Research Computing Platform at the University of Massachusetts Amherst.

\section*{Data Availability}
The prompts, source packet, model responses (including truncated and failed attempts), versioned geometry, evaluator scripts, solver inputs and outputs, and checksum manifests are archived in a research repository (\url{https://github.com/Ehsan-Roohi/historical-aircraft-llm}). Records from V14 onward are held in the author's archive and will be added to a fixed public release, with a persistent identifier, before publication. The AVL executable and copyrighted third-party material are not redistributed.

\bibliography{references}

\begin{thebibliography}{39}
\newcommand{\enquote}[1]{``#1''}
\providecommand{\natexlab}[1]{#1}
\providecommand{\url}[1]{\texttt{#1}}
\providecommand{\urlprefix}{URL }
\expandafter\ifx\csname urlstyle\endcsname\relax
  \providecommand{\doi}[1]{doi:\discretionary{}{}{}#1}\else
  \providecommand{\doi}{doi:\discretionary{}{}{}\begingroup
  \urlstyle{rm}\Url}\fi

\bibitem[{Tong et~al.(2025)Tong, Luo, Ren, Zhang, Xing, and Du}]{Tong2025}
Tong, Y., Luo, M., Ren, S., Zhang, Z., Xing, C., and Du, Z., \enquote{A Rapidly
  Structured Aircraft Concept Design Method Based on Generative Artificial
  Intelligence,} \emph{Chinese Journal of Aeronautics}, Vol.~38, No.~10, 2025,
  p. Paper 103629.
\newblock \doi{10.1016/j.cja.2025.103629}.

\bibitem[{Krus(2024)}]{Krus2024}
Krus, P., \enquote{Large Language Model in Aircraft System Design,} 34th
  Congress of the International Council of the Aeronautical Sciences (ICAS
  2024), Paper 0514, 2024.
\newblock
  \url{https://www.icas.org/icas_archive/icas2024/data/papers/icas2024_0514_paper.pdf}.

\bibitem[{Liu et~al.(2026)Liu, Shen, Zhang, Hou, Wang, Luo, and
  Zhang}]{Liu2026iDesignGPT}
Liu, S., Shen, Y., Zhang, Y., Hou, Z., Wang, X., Luo, J., and Zhang, Z.,
  \enquote{{iDesignGPT} Enhances Conceptual Design via Large Language Model
  Agentic Workflows,} \emph{Nature Communications}, Vol.~17, 2026, p. Paper
  1997.
\newblock \doi{10.1038/s41467-026-68672-1}.

\bibitem[{Samplawski et~al.(2025)Samplawski, Cobb, and
  Jha}]{Samplawski2025AGENT}
Samplawski, C., Cobb, A.~D., and Jha, S., \enquote{{AGENT}: An Aerial Vehicle
  Generation and Design Tool Using Large Language Models,} arXiv preprint
  arXiv:2504.08981, 2025.
\newblock \doi{10.48550/arXiv.2504.08981}.

\bibitem[{Cobb et~al.(2023)Cobb, Roy, Elenius, Heim, Swenson, Whittington,
  Walker, Bapty, Hite, Ramani, McComb, and Jha}]{Cobb2023AircraftVerse}
Cobb, A.~D., Roy, A., Elenius, D., Heim, F.~M., Swenson, B., Whittington, S.,
  Walker, J.~D., Bapty, T., Hite, J., Ramani, K., McComb, C., and Jha, S.,
  \enquote{{AircraftVerse}: A Large-Scale Multimodal Dataset of Aerial Vehicle
  Designs,} \emph{Advances in Neural Information Processing Systems 36,
  Datasets and Benchmarks Track}, 2023.

\bibitem[{Raymer(2018)}]{Raymer2018}
Raymer, D.~P., \emph{Aircraft Design: A Conceptual Approach},
  6\textsuperscript{th} ed., AIAA Education Series, AIAA, Reston, VA, 2018.

\bibitem[{Roskam(2018{\natexlab{a}})}]{RoskamI}
Roskam, J., \emph{Airplane Design, Part {I}: Preliminary Sizing of Airplanes},
  DARcorporation, Lawrence, KS, 2018{\natexlab{a}}.
\newblock Reprint, ISBN 978-1-884885-42-6.

\bibitem[{Roskam(2018{\natexlab{b}})}]{RoskamII}
Roskam, J., \emph{Airplane Design, Part {II}: Preliminary Configuration Design
  and Integration of the Propulsion System}, DARcorporation, Lawrence, KS,
  2018{\natexlab{b}}.
\newblock Reprint, ISBN 978-1-884885-43-3.

\bibitem[{Roskam(2018{\natexlab{c}})}]{RoskamV}
Roskam, J., \emph{Airplane Design, Part {V}: Component Weight Estimation},
  DARcorporation, Lawrence, KS, 2018{\natexlab{c}}.
\newblock Reprint, ISBN 978-1-884885-50-1.

\bibitem[{Roskam(2008)}]{RoskamVI}
Roskam, J., \emph{Airplane Design, Part {VI}: Preliminary Calculation of
  Aerodynamic, Thrust and Power Characteristics}, DARcorporation, Lawrence, KS,
  2008.
\newblock Reprint, ISBN 978-1-884885-52-5.

\bibitem[{Madaan et~al.(2023)Madaan, Tandon, Gupta, Hallinan, Gao, Wiegreffe,
  Alon, Dziri, Prabhumoye, Yang, Gupta, Majumder, Hermann, Welleck,
  Yazdanbakhsh, and Clark}]{Madaan2023SelfRefine}
Madaan, A., Tandon, N., Gupta, P., Hallinan, S., Gao, L., Wiegreffe, S., Alon,
  U., Dziri, N., Prabhumoye, S., Yang, Y., Gupta, S., Majumder, B.~P., Hermann,
  K., Welleck, S., Yazdanbakhsh, A., and Clark, P., \enquote{Self-Refine:
  Iterative Refinement with Self-Feedback,} \emph{Advances in Neural
  Information Processing Systems 36}, 2023.
\newblock \doi{10.52202/075280-2019}.

\bibitem[{Shinn et~al.(2023)Shinn, Cassano, Gopinath, Narasimhan, and
  Yao}]{Shinn2023Reflexion}
Shinn, N., Cassano, F., Gopinath, A., Narasimhan, K., and Yao, S.,
  \enquote{Reflexion: Language Agents with Verbal Reinforcement Learning,}
  \emph{Advances in Neural Information Processing Systems 36}, 2023.

\bibitem[{Huang et~al.(2024)Huang, Chen, Mishra, Zheng, Yu, Song, and
  Zhou}]{Huang2024SelfCorrect}
Huang, J., Chen, X., Mishra, S., Zheng, H.~S., Yu, A.~W., Song, X., and Zhou,
  D., \enquote{Large Language Models Cannot Self-Correct Reasoning Yet,}
  \emph{Twelfth International Conference on Learning Representations (ICLR)},
  2024.

\bibitem[{Chanute(1894)}]{Chanute1894}
Chanute, O., \emph{Progress in Flying Machines}, American Engineer and Railroad
  Journal, New York, 1894.

\bibitem[{Wright(1901)}]{Wright1901}
Wright, W., \enquote{Some Aeronautical Experiments,} \emph{Journal of the
  Western Society of Engineers}, Vol.~6, 1901.
\newblock Address delivered 18 Sept. 1901; author-revised reprint, Wilbur and
  Orville Wright Papers, Library of Congress.

\bibitem[{Culick(2003)}]{Culick2003}
Culick, F. E.~C., \enquote{The {Wright} Brothers: First Aeronautical Engineers
  and Test Pilots,} \emph{AIAA Journal}, Vol.~41, No.~6, 2003, pp. 985--1006.
\newblock \doi{10.2514/2.2046}.

\bibitem[{{National Air and Space Museum}(2026)}]{NASM1903}
{National Air and Space Museum}, \enquote{1903 {Wright} Flyer,} Smithsonian
  Institution collection record A19610048000, 2026.
\newblock Retrieved 27 Sept. 2026,
  \url{https://airandspace.si.edu/collection-objects/1903-wright-flyer/nasm_A19610048000}.

\bibitem[{Kochersberger et~al.(2002)Kochersberger, Ash, Britcher, Landman,
  Sandusky, and Hyde}]{Kochersberger2002}
Kochersberger, K., Ash, R., Britcher, C., Landman, D., Sandusky, R., and Hyde,
  K., \enquote{An Evaluation of the {Wright} 1901 Glider Using Full Scale Wind
  Tunnel Data,} AIAA Paper 2002-1134, 2002.

\bibitem[{Padfield and Lawrence(2003)}]{Padfield2003Glider}
Padfield, G.~D., and Lawrence, B., \enquote{The Birth of Flight Control: An
  Engineering Analysis of the {Wright} Brothers' 1902 Glider,} \emph{The
  Aeronautical Journal}, Vol. 107, No. 1078, 2003, pp. 697--718.
\newblock \doi{10.1017/S0001924000013464}.

\bibitem[{Lawrence and Padfield(2005)}]{Lawrence2005Glider}
Lawrence, B., and Padfield, G.~D., \enquote{Handling-Qualities Analysis of the
  {Wright} Brothers' 1902 Glider,} \emph{Journal of Aircraft}, Vol.~42, No.~1,
  2005, pp. 224--236.
\newblock \doi{10.2514/1.6091}.

\bibitem[{Cherne et~al.(2000)Cherne, Culick, and Zell}]{Cherne2000}
Cherne, J., Culick, F. E.~C., and Zell, P., \enquote{The {AIAA} 1903 {Wright}
  ``{Flyer}'' Project Prior to Full-Scale Tests at {NASA} {Ames} Research
  Center,} AIAA Paper 2000-0511, 2000.

\bibitem[{Jex et~al.(2000)Jex, Grimm, Latz, and Hange}]{Jex2000}
Jex, H.~R., Grimm, R., Latz, J., and Hange, C., \enquote{Full-Scale 1903
  {Wright} {Flyer} Wind Tunnel Test Results from the {NASA} {Ames} Research
  Center,} AIAA Paper 2000-0512, 2000.
\newblock Slide presentation associated with the paper.

\bibitem[{Lawrence and Padfield(2006)}]{Lawrence2006Flyer3}
Lawrence, B., and Padfield, G.~D., \enquote{Flight Handling Qualities of the
  {Wright} Brothers' 1905 {Flyer} 3,} \emph{Journal of Aircraft}, Vol.~43,
  No.~5, 2006, pp. 1307--1316.
\newblock \doi{10.2514/1.19607}.

\bibitem[{Culick and Jex(1985)}]{CulickJex1985}
Culick, F. E.~C., and Jex, H.~R., \enquote{Aerodynamics, Stability and Control
  of the 1903 {Wright} {Flyer},} AIAA Wright Flyer Project Report WF 84/09-1,
  Systems Technology, Inc., 1985.

\bibitem[{Padfield and Lawrence(2005)}]{Padfield2005Practical}
Padfield, G.~D., and Lawrence, B., \enquote{The Birth of the Practical
  Aeroplane: An Appraisal of the {Wright} Brothers' Achievements in 1905,}
  \emph{The Aeronautical Journal}, Vol. 109, 2005, pp. 421--437.

\bibitem[{Papachristodoulou and Culick(2003)}]{Papachristodoulou2003}
Papachristodoulou, A.~N., and Culick, F. E.~C., \enquote{Flight Mechanics of
  the {Wright} Aircraft 1903--1912,} AIAA Paper 2003-0097, 2003.

\bibitem[{Raffel et~al.(2019)Raffel, Wienke, and Dillmann}]{Raffel2019}
Raffel, M., Wienke, F., and Dillmann, A., \enquote{Flight-Testing Stability and
  Controllability of {Otto} {Lilienthal}'s Monoplane Design from 1893,}
  \emph{Journal of Aircraft}, Vol.~56, No.~4, 2019, pp. 1735--1742.
\newblock \doi{10.2514/1.C035399}.

\bibitem[{Raffel et~al.(2021)Raffel, Wienke, and Dillmann}]{Raffel2021}
Raffel, M., Wienke, F., and Dillmann, A., \enquote{Flying Qualities of {Otto}
  {Lilienthal}'s Large Biplane,} \emph{Journal of Aircraft}, Vol.~58, No.~2,
  2021, pp. 413--419.
\newblock \doi{10.2514/1.C036022}.

\bibitem[{Raffel et~al.(2022)Raffel, Wienke, Schwarz, and
  Dillmann}]{Raffel2022}
Raffel, M., Wienke, F., Schwarz, C., and Dillmann, A., \enquote{Flight Controls
  of {Otto} {Lilienthal}'s Experimental Monoplane from 1895,} \emph{Journal of
  Aircraft}, Vol.~59, No.~6, 2022, pp. 1616--1625.
\newblock \doi{10.2514/1.C037047}.

\bibitem[{Wienke et~al.(2021)Wienke, Raffel, and Dillmann}]{Wienke2021}
Wienke, F., Raffel, M., and Dillmann, A., \enquote{Wind-Tunnel Testing of
  {Otto} {Lilienthal}'s Production Aircraft from 1893,} \emph{AIAA Journal},
  Vol.~59, No.~4, 2021, pp. 1342--1351.
\newblock \doi{10.2514/1.J059831}.

\bibitem[{Drela and Youngren(2022)}]{DrelaAVL}
Drela, M., and Youngren, H., \emph{{AVL} 3.40 User Primer}, Massachusetts
  Institute of Technology, Cambridge, MA, 2022.
\newblock Solver version 3.52 was executed in this study.

\bibitem[{Drela(2014)}]{Drela2014}
Drela, M., \emph{Flight Vehicle Aerodynamics}, MIT Press, Cambridge, MA, 2014.

\bibitem[{Katz and Plotkin(2001)}]{Katz2001}
Katz, J., and Plotkin, A., \emph{Low-Speed Aerodynamics}, 2\textsuperscript{nd}
  ed., Cambridge University Press, Cambridge, England, U.K., 2001.
\newblock \doi{10.1017/CBO9780511810329}.

\bibitem[{Oberkampf and Trucano(2002)}]{Oberkampf2002}
Oberkampf, W.~L., and Trucano, T.~G., \enquote{Verification and Validation in
  Computational Fluid Dynamics,} \emph{Progress in Aerospace Sciences},
  Vol.~38, No.~3, 2002, pp. 209--272.

\bibitem[{Etkin and Reid(1996)}]{Etkin1996}
Etkin, B., and Reid, L.~D., \emph{Dynamics of Flight: Stability and Control},
  3\textsuperscript{rd} ed., Wiley, New York, 1996.

\bibitem[{Senalik and Farber(2021)}]{Senalik2021}
Senalik, C.~A., and Farber, B., \enquote{Mechanical Properties of Wood,}
  \emph{Wood Handbook: Wood as an Engineering Material}, General Technical
  Report FPL-GTR-282, U.S. Department of Agriculture, Forest Service, Forest
  Products Laboratory, Madison, WI, 2021, Chap.~5.

\bibitem[{Ash et~al.(2001)Ash, Miley, Landman, and Hyde}]{Ash2001}
Ash, R.~L., Miley, S.~J., Landman, D., and Hyde, K.~W., \enquote{Evolution of
  {Wright} {Flyer} Propellers between 1903 and 1912,} AIAA Paper 2001-0309,
  2001.

\bibitem[{Anderson(1986)}]{Anderson1986}
Anderson, S.~B., \enquote{A Look at Handling Qualities of Canard
  Configurations,} NASA TM 88354, NASA, 1986.

\bibitem[{Cooper and Harper(1969)}]{CooperHarper1969}
Cooper, G.~E., and Harper, J., R.~P., \enquote{The Use of Pilot Rating in the
  Evaluation of Aircraft Handling Qualities,} NASA TN D-5153, NASA, 1969.

\end{thebibliography}


\begin{thebibliography}{11}
\newcommand{\enquote}[1]{``#1''}
\providecommand{\natexlab}[1]{#1}
\providecommand{\url}[1]{\texttt{#1}}
\providecommand{\urlprefix}{URL }
\expandafter\ifx\csname urlstyle\endcsname\relax
  \providecommand{\doi}[1]{doi:\discretionary{}{}{}#1}\else
  \providecommand{\doi}{doi:\discretionary{}{}{}\begingroup
  \urlstyle{rm}\Url}\fi

\bibitem[{Daniels(1903)}]{Daniels1903}
Daniels, J.~T., \enquote{First Flight, 120 Feet in 12 Seconds, 10:35 a.m.;
  {Kitty} {Hawk}, {North} {Carolina},} Photograph, Library of Congress item
  00652085, 1903.
\newblock \url{https://www.loc.gov/item/00652085/}.

\bibitem[{{National Air and Space Museum}(2026)}]{NASM1903}
{National Air and Space Museum}, \enquote{1903 {Wright} Flyer,} Smithsonian
  Institution collection record A19610048000, 2026.
\newblock Retrieved 27 Sept. 2026,
  \url{https://airandspace.si.edu/collection-objects/1903-wright-flyer/nasm_A19610048000}.

\bibitem[{Ash et~al.(2001)Ash, Miley, Landman, and Hyde}]{Ash2001}
Ash, R.~L., Miley, S.~J., Landman, D., and Hyde, K.~W., \enquote{Evolution of
  {Wright} {Flyer} Propellers between 1903 and 1912,} AIAA Paper 2001-0309,
  2001.

\bibitem[{Jex et~al.(2000)Jex, Grimm, Latz, and Hange}]{Jex2000}
Jex, H.~R., Grimm, R., Latz, J., and Hange, C., \enquote{Full-Scale 1903
  {Wright} {Flyer} Wind Tunnel Test Results from the {NASA} {Ames} Research
  Center,} AIAA Paper 2000-0512, 2000.
\newblock Slide presentation associated with the paper.

\bibitem[{Papachristodoulou and Culick(2003)}]{Papachristodoulou2003}
Papachristodoulou, A.~N., and Culick, F. E.~C., \enquote{Flight Mechanics of
  the {Wright} Aircraft 1903--1912,} AIAA Paper 2003-0097, 2003.

\bibitem[{Padfield and Lawrence(2005)}]{Padfield2005Practical}
Padfield, G.~D., and Lawrence, B., \enquote{The Birth of the Practical
  Aeroplane: An Appraisal of the {Wright} Brothers' Achievements in 1905,}
  \emph{The Aeronautical Journal}, Vol. 109, 2005, pp. 421--437.

\bibitem[{Lawrence and Padfield(2006)}]{Lawrence2006Flyer3}
Lawrence, B., and Padfield, G.~D., \enquote{Flight Handling Qualities of the
  {Wright} Brothers' 1905 {Flyer} 3,} \emph{Journal of Aircraft}, Vol.~43,
  No.~5, 2006, pp. 1307--1316.
\newblock \doi{10.2514/1.19607}.

\bibitem[{Strauss(2025)}]{Strauss2025}
Strauss, M., \enquote{{Wilbur} and {Orville} {Wright}'s 1909 Triumph for the
  {U.S.} {Army},} \emph{Air \& Space Quarterly}, Vol.~13, 2025.
\newblock National Air and Space Museum, Winter 2025.

\bibitem[{Culick and Jex(1985)}]{CulickJex1985}
Culick, F. E.~C., and Jex, H.~R., \enquote{Aerodynamics, Stability and Control
  of the 1903 {Wright} {Flyer},} AIAA Wright Flyer Project Report WF 84/09-1,
  Systems Technology, Inc., 1985.

\bibitem[{Drela and Youngren(2022)}]{DrelaAVL}
Drela, M., and Youngren, H., \emph{{AVL} 3.40 User Primer}, Massachusetts
  Institute of Technology, Cambridge, MA, 2022.
\newblock Solver version 3.52 was executed in this study.

\bibitem[{Senalik and Farber(2021)}]{Senalik2021}
Senalik, C.~A., and Farber, B., \enquote{Mechanical Properties of Wood,}
  \emph{Wood Handbook: Wood as an Engineering Material}, General Technical
  Report FPL-GTR-282, U.S. Department of Agriculture, Forest Service, Forest
  Products Laboratory, Madison, WI, 2021, Chap.~5.

\end{thebibliography}

\end{document}


\maketitle

\noindent This document contains material removed from the main article to meet the journal's length limit. Nothing has been deleted from the evidence record: every figure, table, and result of the earlier full-length draft is either in the main article, in this supplement, or in the archived repository. Symbols follow the Nomenclature of the main article. Section, figure, table, and equation numbers prefixed with ``S'' refer to this supplement; unprefixed numbers refer to the main article. Evidence levels E0--E4 are defined in Sec.~II.C of the main article. Reference numbers in this supplement are independent of those in the main article.

\section{The Wright Aircraft as a Reference}

\subsection{Historical Configuration and Evolution}
\begin{figure}[H]
\centering
\includegraphics[width=0.8\linewidth]{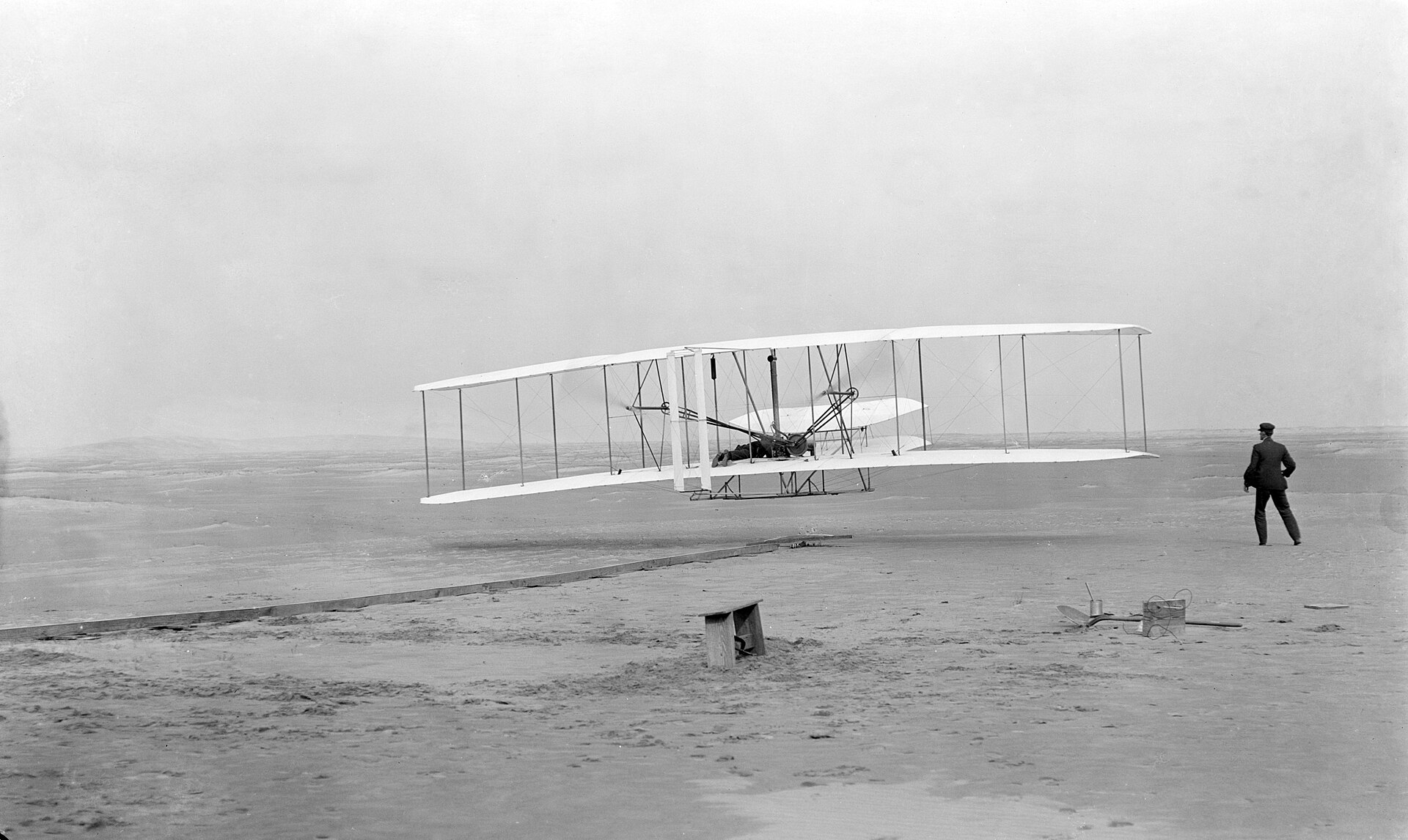}
\caption{Flyer I during its first flight, 17 December 1903. Photograph by J.~T.~Daniels; Library of Congress \cite{Daniels1903}.}\label{fig:wrightphoto}
\end{figure}

Figure~\ref{fig:wrightphoto} records Flyer I in flight on 17 December 1903 \cite{Daniels1903}. The photograph shows a prone operator on the lower wing, two vertically separated wing decks, and the forward pitch-control surface. It establishes that the complete machine flew under the recorded conditions; it does not supply component coordinates, masses, control gearing, or aerodynamic coefficients.

The 1903 Flyer retained two fabric-covered, braced wing decks, wing-warp roll control, a forward pitch-control surface, and a linked aft vertical rudder. Chains drove two counter-rotating pusher propellers from a roughly 12-hp engine; the propellers were designed as rotating lifting surfaces rather than flat blades \cite{NASM1903,Ash2001}. In the 1999 full-scale replica tunnel program, the reproduced propellers at the stand's permitted maximum of 340 rpm did not produce thrust equal to drag at the selected 25-kt condition \cite{Jex2000}. That limitation of a particular replica test does not overturn the recorded flights; it shows why rotational speed, delivered shaft power, advance ratio, transmission losses, and installed drag must be matched before any concept is declared capable of level flight. Fabric billowing in the same replica increased effective camber, and the flexible canard was markedly less effective than in smaller rigid models; the replica was locally reinforced for the tunnel sting, so its data are not proof of the 1903 airframe's strength \cite{Jex2000}.

The subsequent machines were revisions, not repetitions. The 1904 Flyer II changed camber, structure, and power plant; moving mass aft initially aggravated pitch handling, and forward ballast and control-arm changes followed. In 1905, Flyer III underwent several changes in one season, including removal of the forward vertical ``blinkers,'' an enlarged canard, enlarged and more distant aft vertical surfaces, and a move toward more independent rudder operation. Its longer control moment arms increased authority and pitch damping even though the canard configuration did not become passively stable in pitch \cite{Papachristodoulou2003,Padfield2005Practical,Lawrence2006Flyer3}. By 1905 the engine was reported at roughly 21 hp \cite{Lawrence2006Flyer3}. The 1909 Military Flyer still used a front elevator, wing warping, an aft rudder, and two chain-driven pushers \cite{Strauss2025}, whereas the 1910 Model B moved pitch control to an aft elevator \cite{Papachristodoulou2003}. A ``Wright-like'' claim must therefore identify the year, loading, geometry, control linkage, and powertrain.

\subsection{Published Stability Quantities}
Table~\ref{tab:wrightderiv} collects published stability quantities. They belong to the stated replica or simulation and must not be transferred to any generated design. The fixed-control static margin is $SM=-C_{m_\alpha}/C_{L_\alpha}$; the 1905 study instead reports $H_n=\partial C_M/\partial C_L$ as a positive magnitude of instability, which must not be read as a restoring margin.

\begin{table}[H]
\centering\small
\caption{Selected published Wright stability quantities}\label{tab:wrightderiv}
\begin{tabularx}{\linewidth}{@{}p{30mm}p{30mm}p{32mm}L@{}}
\toprule
Configuration & Quantity & Reported value & Evidence and qualification\\
\midrule
1903 Flyer replica & Static margin & about $-0.25$ ($-25\%$ MAC) & Full-scale Ames tunnel interpretation; reference CG near $0.30\bar c$, neutral point near $0.05\bar c$; about 25 kt \cite{Jex2000}\\
1903 Flyer model & $C_{m_q}$ & about $-1.53$ & Estimated pitch damping in a reconstruction model, not an in-flight measurement \cite{Lawrence2006Flyer3}\\
1903 Flyer model & Unstable pitch pole; time to double & $+1.6861$~s$^{-1}$; 0.41~s & Linearized reconstruction; varies with mass and flight condition \cite{Lawrence2006Flyer3}\\
1905 Flyer III & $C_{n_\beta}$ & $+0.0403$~rad$^{-1}$ & Final configuration, $-16<\beta<16$~deg, model/tunnel study \cite{Lawrence2006Flyer3}\\
1905 Flyer III & $C_{m_q}$ & about $-2.62$; alternative $-4.67$ & Two published computational estimates, retained separately \cite{Lawrence2006Flyer3,Papachristodoulou2003}\\
1905 Flyer III & Unstable pitch pole; time to double & $+0.3162$~s$^{-1}$; 2.192~s & Slower divergence than 1903 despite greater static instability \cite{Lawrence2006Flyer3}\\
1905 Flyer III & Roll; Dutch roll; spiral poles & $-3.8984$; $-0.4944\pm1.2038i$; $+0.2499$~s$^{-1}$ & Linearized 26-kt model; spiral remains divergent \cite{Lawrence2006Flyer3}\\
\bottomrule
\end{tabularx}
\end{table}

The 1905 analysis also quotes a 1903 directional slope $C_{n_\beta}\approx+0.0368$~rad$^{-1}$ from the Ames work; this is a secondary transcription. An earlier 2005 account prints $+0.00403$~rad$^{-1}$ for the final 1905 configuration, whereas the later detailed study prints $+0.0403$~rad$^{-1}$; this factor-of-ten discrepancy is flagged rather than resolved \cite{Padfield2005Practical,Lawrence2006Flyer3}.

These results explain how the Wrights could fly without modern eigenvalue analysis. A positive open-loop pitch pole means a small disturbance grows unless an external action intervenes; it does not mean that no controllable trajectory exists. In reconstructed pilot--aircraft models, increasing attitude feedback can suppress the nonoscillatory pitch divergence but can also reduce the damping of another mode, especially with perception and neuromuscular delay; the same feedback that was tolerable in the more damped 1905 model destabilized an oscillatory mode of the 1903 model \cite{CulickJex1985,Lawrence2006Flyer3,Padfield2005Practical}. For lateral control, wing warp produced adverse yaw; the linked rudder helped initial correction, but tight low-speed turns could combine sideslip, high inboard-wing incidence, and a growing spiral. The 1905 analysis attributes improved recovery to changed rudder authority and linkage and to better speed control in turns \cite{Lawrence2006Flyer3,Padfield2005Practical}.

\subsection{Lifting-Surface Reconstruction}
\begin{figure}[H]
\centering
\includegraphics[width=\linewidth]{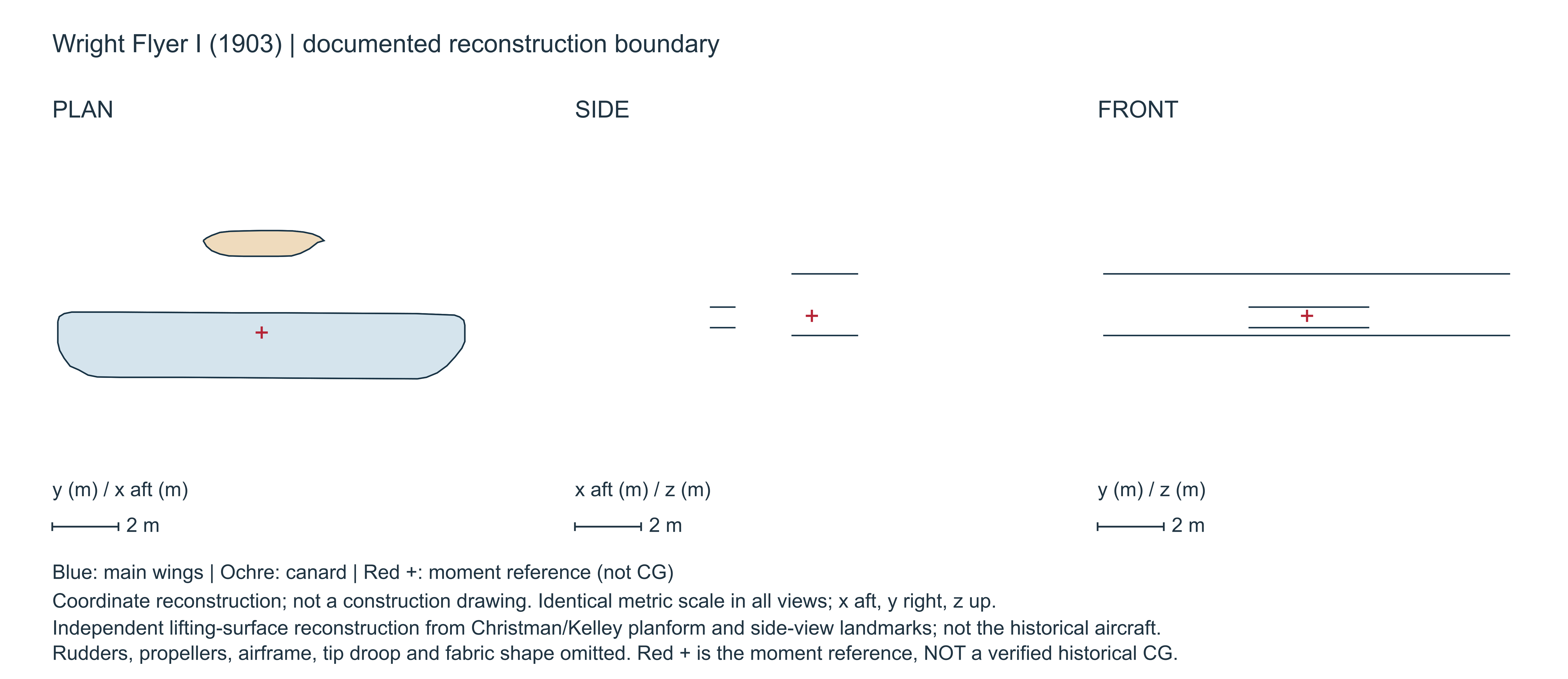}
\caption{Evaluator reconstruction of the 1903 Flyer's lifting surfaces (plan, side, and front views).}\label{fig:wright3v}
\end{figure}

Figure~\ref{fig:wright3v} shows the four-surface reconstruction of the 1903 main decks and canard used as a plausibility check. Propellers, transmission, rudders, pilot, engine, launch rail, truss, wing-warp deformation, and fabric shape are omitted. The red cross is the assumed moment reference at $0.3c$, not a measured CG.

\begin{figure}[H]
\centering
\includegraphics[width=0.9\linewidth]{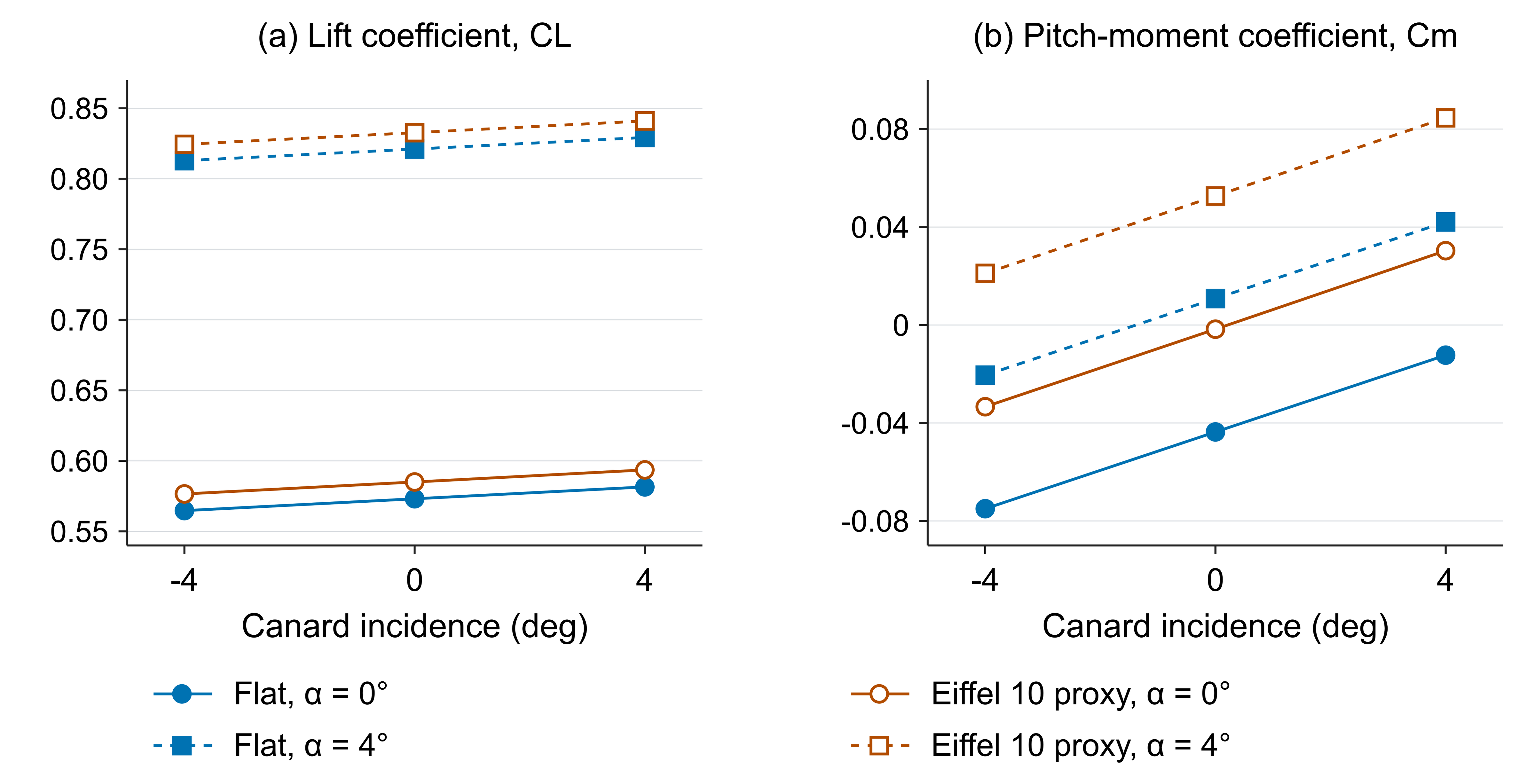}
\caption{Wright reconstruction sensitivity to canard incidence and section at aircraft angles of attack of 0 and 4 deg: a) lift coefficient; b) pitching-moment coefficient about the assumed reference.}\label{fig:wrightresp}
\end{figure}

Twenty configuration outputs varied the canard section, incidence, and discretization (Fig.~\ref{fig:wrightresp}). A change of canard section shifts lift modestly compared with a change of aircraft angle of attack; a change of canard incidence moves $C_m$ toward or through zero for some cases. A zero crossing is a moment balance about the assumed reference at one setting; it is not evidence that the historical pilot could reach that setting or that the surrounding response was stable. The provisional Wright statistic used in the main article assumes a 750~lb (340.194~kg) loaded mass and a 518~ft$^2$ area; the reconstruction itself uses 510~ft$^2$, and at 12~m/s with $\alpha=4$~deg its flat-canard fine-mesh case gives $L-W\approx+65$~N.

\section{Initial Proposals (V0)}
\begin{figure}[H]
\centering
\includegraphics[width=\linewidth]{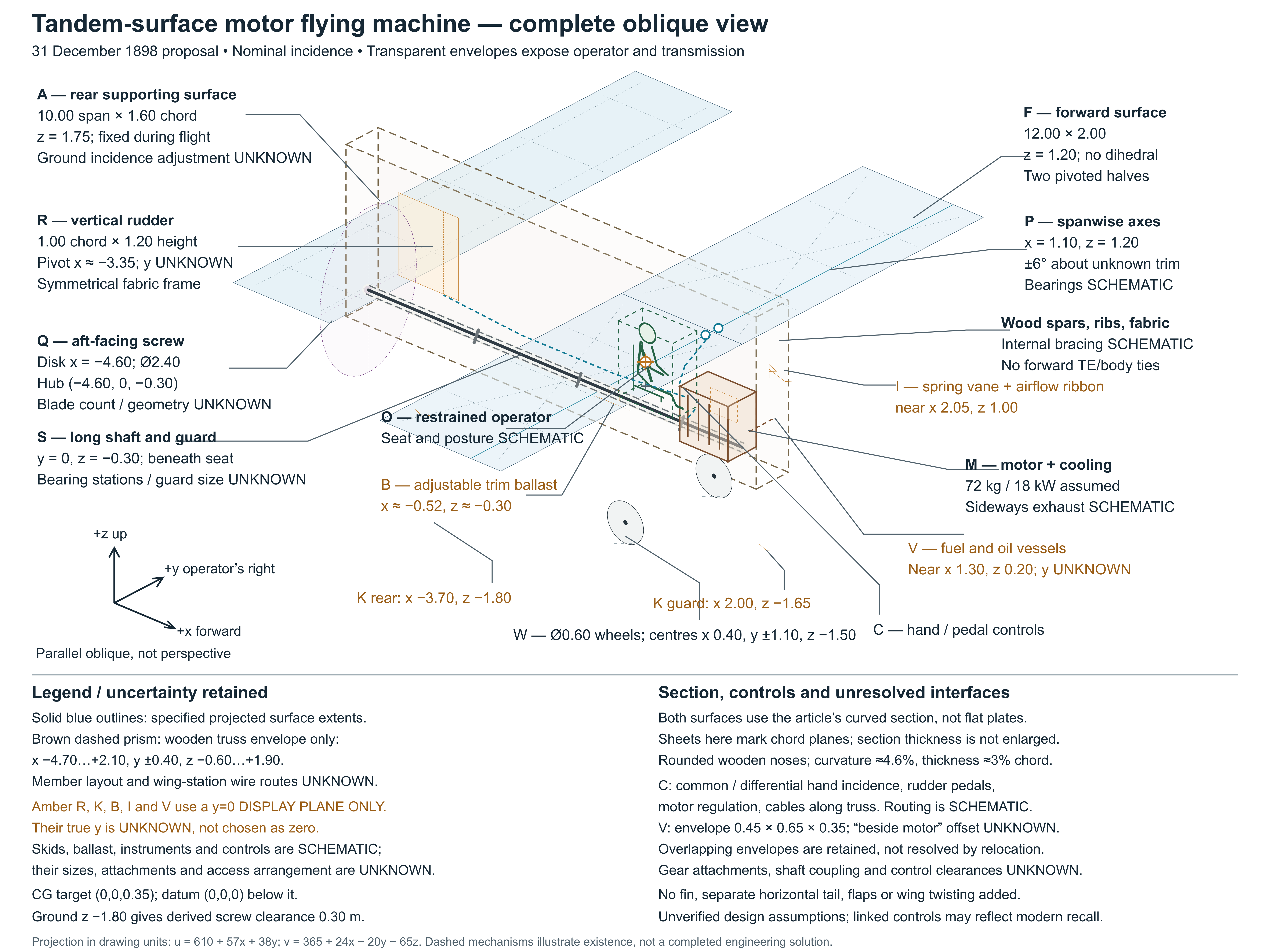}
\caption{Astra V0 model-authored oblique component map. The oblique projection does not indicate an off-center pilot.}\label{fig:astra0}
\end{figure}

\begin{figure}[H]
\centering
\includegraphics[width=\linewidth]{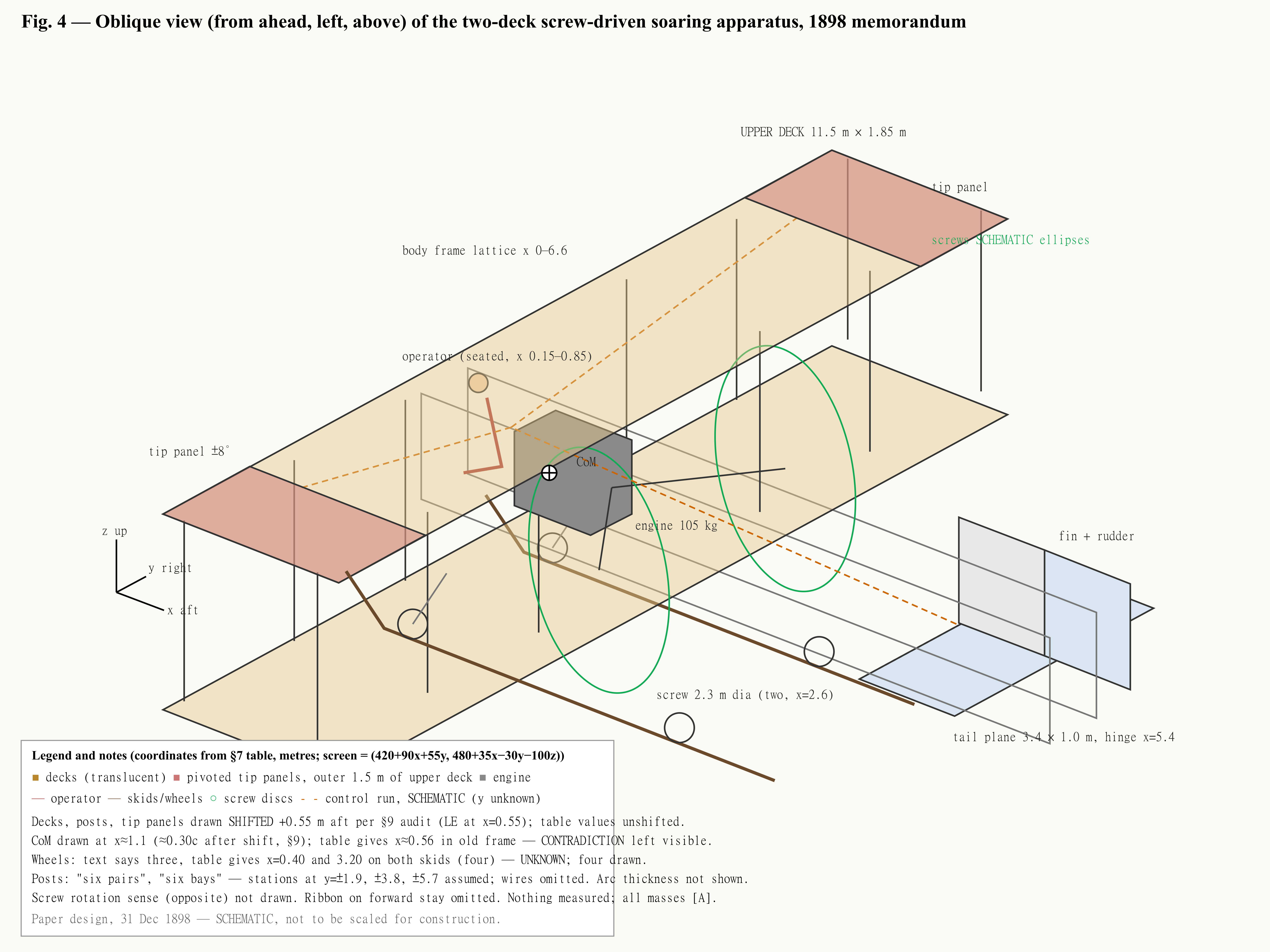}
\caption{Fable V0 model-authored biplane proposal.}\label{fig:fable0}
\end{figure}

\begin{figure}[H]
\centering
\includegraphics[width=\linewidth]{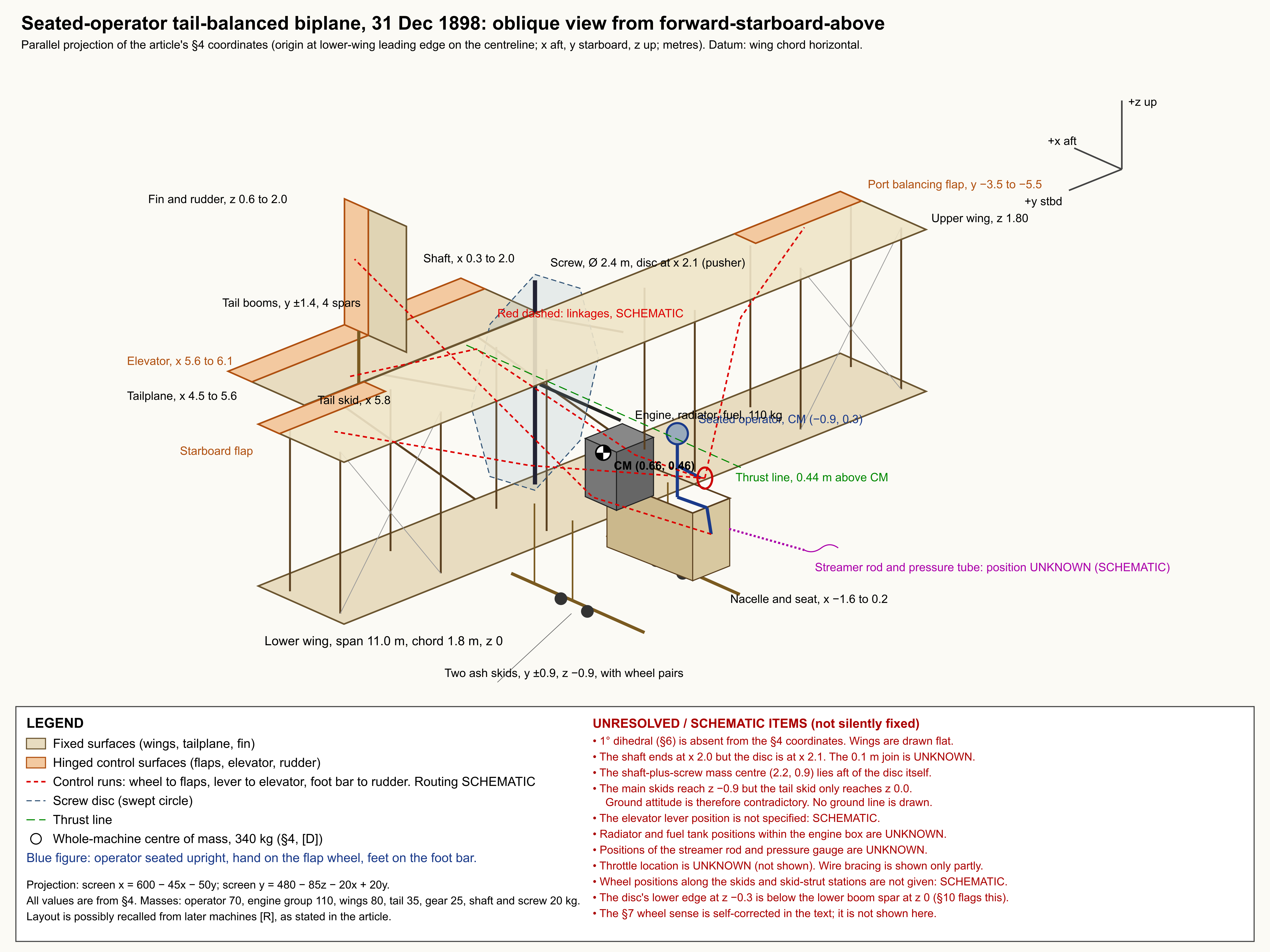}
\caption{Opus V0 model-authored biplane proposal.}\label{fig:opus0}
\end{figure}

Figures~\ref{fig:astra0}--\ref{fig:opus0} reproduce the three model-authored V0 plates. The smallest original lettering is below print-legible size; the component keys below are provided for that reason, and the evaluator-labeled details appear as Fig.~2 of the main article.

\paragraph{Astra key.} The forward surface (F) is a $12.0\times2.0$~m pair of pivoted halves whose common and differential motion was proposed for pitch and roll. The rear supporting surface (A) is $10.0\times1.6$~m, 0.55~m higher, fixed in flight and adjustable on the ground. In the model's forward-positive coordinates, the forward pivots are near $x=1.10$, $z=1.20$~m, and the rear surface occupies $x=-3.50$ to $-1.90$~m at $z=1.75$~m. A proposed 72~kg, 18~kW motor (M) drives a 2.4~m aft-facing propeller (Q) at $x=-4.60$, $z=-0.30$~m through a long guarded shaft (S) below the operator (O), who sits within $y=\pm0.30$~m of the centerline. Pivot bearings (P), rudder (R), hand and pedal controls (C), fuel and oil vessels (V), trim ballast (B), a spring vane (I), wheels (W), and skids (K) are located schematically. The dashed prism is a truss envelope, not a set of resolved members; shaft bearings, coupling, blade geometry, and cable routes are unspecified. For V1, the surface envelopes ($S=40$~m$^2$) and hub height were retained, while the V1 mass ledger, not the pictorial ballast, set the CG and the 0.711~m thrust-line arm.

\paragraph{Fable key.} Two fabric-covered decks of $11.5\times1.85$~m are separated by 1.85~m with posts and crossed wires; rounded tips reduce the $42.55$~m$^2$ rectangular product to the proposed 42~m$^2$. Outer upper-deck tip panels of 1.5~m span, deflecting about $\pm8$~deg, provide roll control; fore--aft hand-lever motion commands the all-moving horizontal tail, lateral lever motion the tip panels, and a foot bar the rudder behind a fixed fin. Two 2.3~m pusher propellers at $y=\pm1.60$~m are specified to counter-rotate, requiring gearing and transverse shafts that the drawing routes only schematically. Twin ash skids and inset wheels support a proposed downhill ground run; the text and coordinate table disagree on whether there are three or four wheels. The stated $x_G\approx0.56$~m conflicts with the approximately 1.14~m obtained by summing the V0 mass stations. V1 is a changed ledger, not a re-expression of either number: its 292~kg rows give $x_G=1.524692$~m with the lower-deck leading edge at $x=1.00$~m. The V1 continuous, leading-edge-hinged tail intersects the fixed fin at the sampled trim commands.

\paragraph{Opus key.} The lower wing is $11.0\times1.8$~m, with an upper wing above it carrying opposite-moving outboard balancing flaps. A forward open nacelle places the seated operator ahead of the lower-wing leading edge, while the engine, radiator, and fuel group occupy the center section. A longitudinal shaft drives a single 2.4~m pusher propeller; twin booms route around the propeller disk to an aft tailplane with elevator and a fin with rudder. A hand wheel, lever, and foot bar command the flaps, elevator, and rudder through schematic runs. The source draws flat wings despite claiming slight dihedral; the shaft ends at $x=2.0$~m while the disk is at $x=2.1$~m; the stated shaft-and-propeller mass center lies aft of the disk; and the skid elevations do not define a common ground line. The 39.6~m$^2$ gross deck area was not reduced to the declared 38~m$^2$ reference area, because no physical cutout was specified; 38~m$^2$ is used only for normalization.

\section{Baseline (V1) Details}

\subsection{Force and Moment Bookkeeping}
\begin{figure}[H]
\centering
\includegraphics[width=0.9\linewidth]{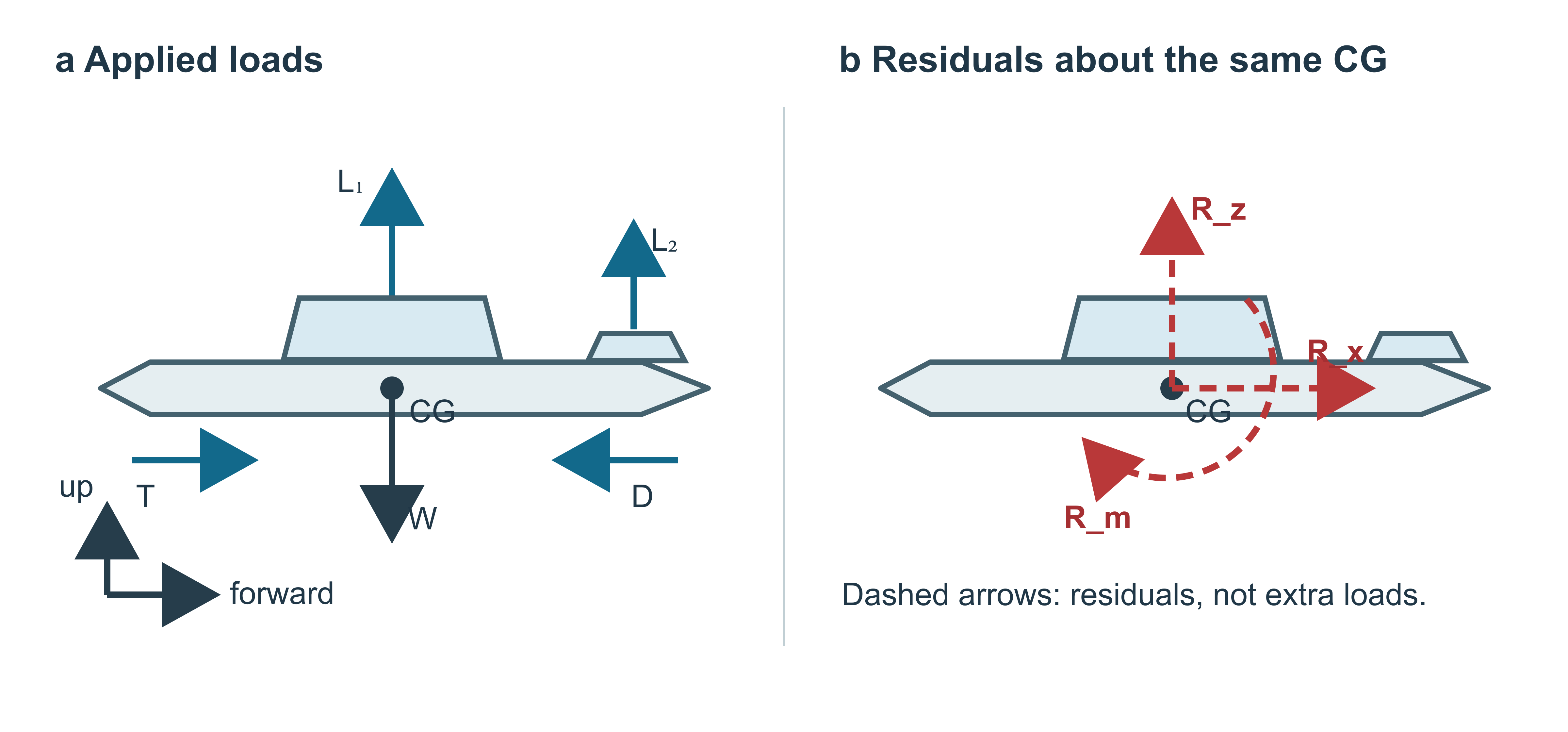}
\caption{Applied forces and residuals in longitudinal balance for a generic configuration.}\label{fig:fmb}
\end{figure}

Figure~\ref{fig:fmb} illustrates the residuals of Eqs.~(2) and (3) of the main article. Residual arrows are diagnostic quantities, not additional applied loads, and arrow positions are not computed centers of pressure.

\subsection{Interpolated Balances, Surface Loads, and Direct Residuals}
Table~\ref{tab:interp} lists representative interpolated solutions at $\alpha=4$~deg, $\Delta C_D=0.05$, and $a_D=0$. Fable's row closes algebraically but requires inadmissible tail motion. Table~\ref{tab:loads} gives the integrated surface loads from two diagnostic replays of the fine-mesh cases; their total-force files were byte-identical to the archived totals. Table~\ref{tab:resid} shows that the archived candidate settings did not close the fine-mesh equations exactly, which motivated the direct retrim of Table~2 in the main article. Each retrim evaluated two commands bracketing the previous setting by 0.1~deg, one secant-predicted command, and an identical-input verification.

\begin{table}[H]
\centering\small
\caption{Representative interpolated balances (not direct trim)}\label{tab:interp}
\begin{tabular}{@{}lrrr@{}}
\toprule
Quantity & Astra & Fable & Opus\\
\midrule
$\delta$, deg & 0.0503 & $-11.2744$ & $-1.8886$\\
$V$, m/s & 15.438 & 12.827 & 16.853\\
$L$, N & 3205.180 & 2836.259 & 3477.407\\
$T\sin\alpha$, N & 31.015 & 27.283 & 33.374\\
$W$, N & 3236.194 & 2863.542 & 3510.781\\
$D=T\cos\alpha$, N & 443.534 & 390.161 & 477.268\\
$M_{\mathrm{aero}}$, N$\cdot$m & $-316.128$ & 18.658 & 207.155\\
$M_T$, N$\cdot$m & 316.128 & $-18.658$ & $-207.155$\\
$P_{\mathrm{shaft}}$, kW & 12.450 & 10.009 & 13.406\\
Engine target, kW & 18 (unverified) & unknown & 13 (unverified)\\
\bottomrule
\end{tabular}
\end{table}

\begin{table}[H]
\centering\small
\caption{Direct fine-mesh lifting-surface loads at the archived candidate settings}\label{tab:loads}
\begin{tabular}{@{}lrr@{}}
\toprule
Surface & Lift, N & Pitching moment about CG, N$\cdot$m\\
\midrule
Astra forward & 2394.207 & 1911.535\\
Astra rear & 802.779 & $-2223.350$\\
Opus lower deck & 1694.552 & $-107.805$\\
Opus upper deck & 1901.859 & $-223.225$\\
Opus horizontal tail & $-120.841$ & 534.266\\
\bottomrule
\end{tabular}
\end{table}

\begin{table}[H]
\centering\small
\caption{Direct fine-mesh balance at the archived candidate settings}\label{tab:resid}
\begin{tabular}{@{}lrr@{}}
\toprule
Quantity & Astra & Opus\\
\midrule
$L+T\sin\alpha$, N & 3228.001 & 3508.944\\
$W$, N & 3236.194 & 3510.781\\
$R_z$, N & $-8.194$ & $-1.837$\\
$D$, N & 442.947 & 474.920\\
$T\cos\alpha$, N & 443.534 & 477.268\\
$R_x$, N & 0.588 & 2.348\\
$M_{\mathrm{aero}}$, N$\cdot$m & $-312.049$ & 203.116\\
$M_T$, N$\cdot$m & 316.128 & $-207.155$\\
$R_m$, N$\cdot$m & 4.079 & $-4.039$\\
\bottomrule
\end{tabular}
\end{table}

The directly evaluated trim states of Table~2 in the main article have $|R_m|/(W\cref)=1.046\times10^{-5}$ (Astra) and $4.622\times10^{-6}$ (Opus), with $W=3236.1945$ and 3510.7807~N, $T=445.2216$ and 476.4139~N, $M_{\mathrm{aero}}=-316.4903$ and $206.2514$~N$\cdot$m, and $M_T=316.5579$ and $-206.2806$~N$\cdot$m. At those states, Astra's forward and rear lifts are 2399.329 and 805.750~N, and Opus's lower deck, upper deck, and tail carry 1695.739, 1903.340, and $-121.464$~N. Rounded component sums differ from printed totals by less than 0.07~N.

\subsection{Fixed-Control Pitch Response}
\begin{figure}[H]
\centering
\includegraphics[width=0.9\linewidth]{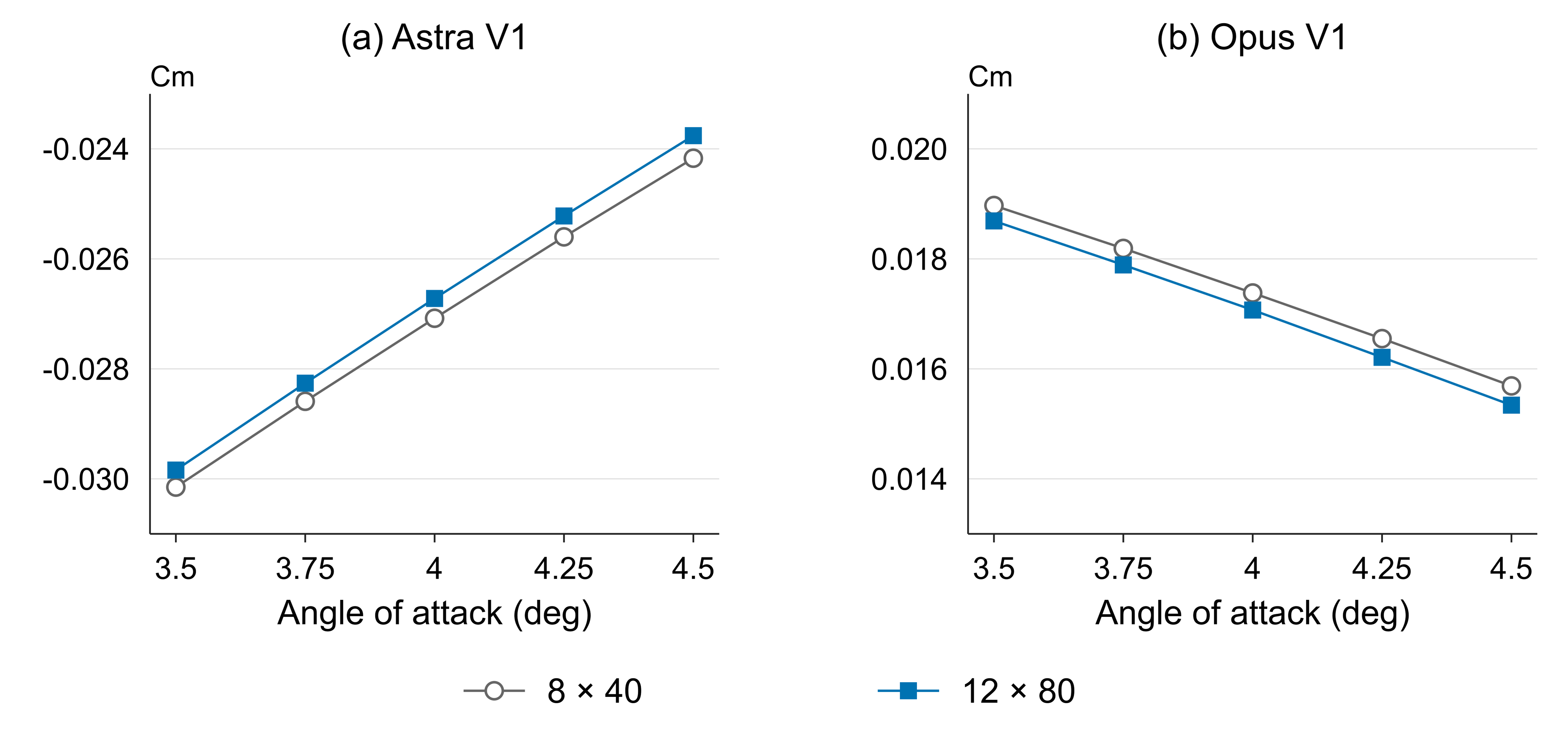}
\caption{Fixed-control pitching-moment response of the V1 trim states on two meshes: a) Astra; b) Opus.}\label{fig:pitch}
\end{figure}

Table~\ref{tab:stab} and Fig.~\ref{fig:pitch} give the fixed-control slopes at the archived candidate settings on both meshes. The aerodynamic $C_m$ does not pass through zero at powered trim because it balances the thrust-line moment. The fine-mesh, constant-height neutral points are $x_N=-0.154507$~m (Astra) and $0.724497$~m (Opus) in their own frames.

\begin{table}[H]
\centering\small
\caption{Fixed-control pitch diagnostics at the archived candidate settings}\label{tab:stab}
\begin{tabular}{@{}llrrr@{}}
\toprule
Design & Mesh & $C_{L_\alpha}$, deg$^{-1}$ & $C_{m_\alpha}$, deg$^{-1}$ & $SM$, \% $\cref$\\
\midrule
Astra & 8/40 & 0.061280 & 0.005980 & $-9.758$\\
Astra & 12/80 & 0.061180 & 0.006080 & $-9.938$\\
Opus & 8/40 & 0.065380 & $-0.003280$ & 5.017\\
Opus & 12/80 & 0.065440 & $-0.003360$ & 5.134\\
\bottomrule
\end{tabular}
\end{table}

\subsection{Structures and Launch}
All three concepts named materials and assemblies but left member sections, joints, or load paths incomplete: Astra lacked a bearing-to-truss and wing-root torque definition, Fable lacked spar, rib, and lattice sizing, and Opus lacked spar, strut, and bracing-wire definition. A finite-element model built from bounding envelopes would have introduced an evaluator-designed structure and was not attempted. Launch claims used unlike assumptions: Fable's 80~m path at a 1:12 slope supplies 19.024~kJ of potential energy at its V1 mass; Astra's approximately 116~m estimate assumes a constant net force of 300~N; Opus's level-turf claim did not subtract aerodynamic drag from its stated thrust excess. No takeoff-distance ranking is possible without matched wind, slope, force histories, and liftoff conditions.

\section{First-Feedback (V2) Details}

\subsection{Force--Moment Diagrams}
\begin{figure}[H]
\centering
\includegraphics[width=0.78\linewidth]{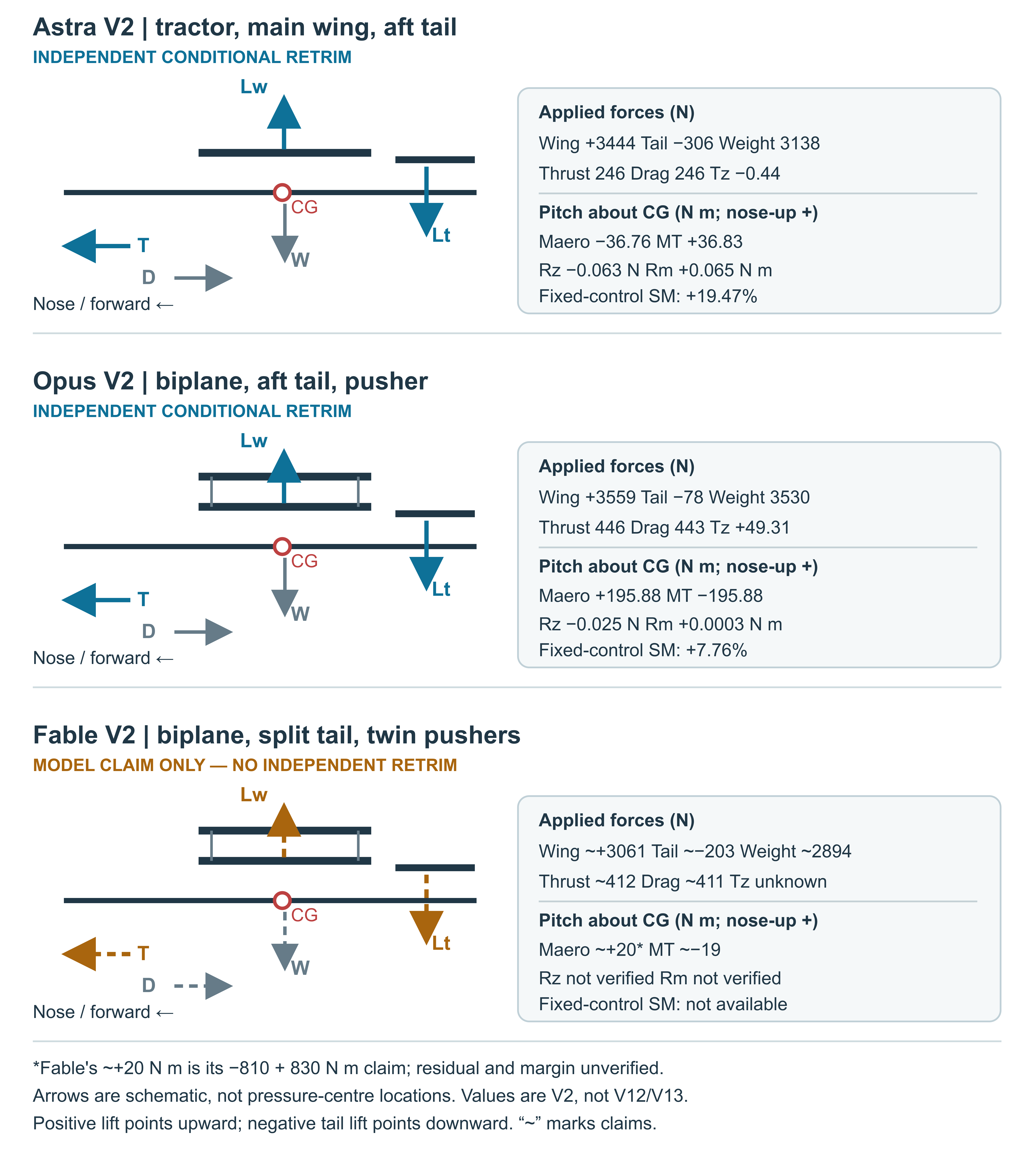}
\caption{Conditional V2 longitudinal loads for Astra and Opus and unverified model-reported loads for Fable; arrow positions are schematic.}\label{fig:v2fm}
\end{figure}

Figure~\ref{fig:v2fm} applies the bookkeeping of Fig.~\ref{fig:fmb} to the three V2 architectures. Astra and Opus values are independent conditional retrims; Fable's are its own unverified estimates. The wing decks of Astra and Opus carry about 3444 and 3559~N, respectively, while their aft tails carry about 306 and 78~N downward. At the finer settings, Astra V2 balances 3138.51~N of lift and $-0.44$~N of vertical thrust against 3138.13~N of weight, with residuals of $-0.063$~N and $+0.065$~N$\cdot$m; Opus V2 balances 3481.06~N of lift and $+49.31$~N of vertical thrust against 3530.39~N, with residuals of $-0.025$~N and about $+0.0003$~N$\cdot$m.

\subsection{Derivative Screens}
Table~\ref{tab:v2deriv} lists the lifting-surface derivatives at the frozen V2 trim states. Directional derivatives near zero reflect the omission of body and fin geometry and cannot establish directional stability. A first attempt at this calculation stopped during memory allocation before producing derivatives; the successful rerun is reported.

\begin{table}[H]
\centering\small
\caption{V2 lifting-surface derivative screen (coarse/fine meshes where shown)}\label{tab:v2deriv}
\begin{tabularx}{\linewidth}{@{}p{42mm}LLL@{}}
\toprule
Quantity & Astra V2 & Fable V2 & Opus V2\\
\midrule
$C_{L_\alpha}$, $C_{m_\alpha}$, deg$^{-1}$ & 0.07292, $-0.01420$ & no independent trim & 0.06444, $-0.00500$\\
$C_{m_q}$, coarse/fine & $-4.6856/-4.7059$ & not evaluated & $-6.6103/-6.6458$\\
$C_{L_q}$, coarse/fine & $6.2869/6.3022$ & not evaluated & $5.5957/5.6109$\\
$C_{l_p}$, fine & $-0.3834$ & not evaluated & $-0.3746$\\
$C_{n_r}$, fine, partial geometry & $-0.0076$ & not evaluated & $-0.0124$\\
$C_{n_\beta}$, fine, partial geometry & about 0 & not evaluated & $-0.00084$\\
$C_{m_{\dot\alpha}}$, $C_{L_{\dot\alpha}}$ & downwash-delay model absent & absent & absent\\
Inertia and eigenmodes & intrinsic inertia absent & absent & absent\\
\bottomrule
\end{tabularx}
\end{table}

\subsection{Reduced Two-State Sign Check}
For a frozen-control trim state with $U=V$, pitch inertia $I_{yy}>0$, and all other couplings omitted only in this diagnostic, the angle-of-attack/pitch-rate system is
\begin{equation}
\begin{bmatrix}\dot\alpha\\\dot q_p\end{bmatrix}
=\begin{bmatrix}Z_\alpha/U&1+Z_q/U\\M_\alpha&M_q\end{bmatrix}
\begin{bmatrix}\alpha\\q_p\end{bmatrix},
\label{eq:reduced}
\end{equation}
with $Z_\alpha=-qSC_{L_\alpha}/m$, $Z_q=-qS\cref C_{L_q}/(2mU)$, $M_\alpha=qS\cref C_{m_\alpha}/I_{yy}$, and $M_q=qS\cref^{2}C_{m_q}/(2I_{yy}U)$, where angular derivatives are per radian. A negative trace and positive determinant hold for any finite $I_{yy}>0$ for both V2 designs (Table~\ref{tab:reduced}) and also for both V1 designs (Table~\ref{tab:v1v2}). This is a necessary-condition screen only: it ignores speed and gravity coupling, delayed downwash, propulsive and body contributions, and pilot response, and it gives no frequency, damping ratio, or handling rating.

\begin{table}[H]
\centering\small
\caption{Reduced two-state sign check for the V2 lifting-surface models}\label{tab:reduced}
\begin{tabular}{@{}lrr@{}}
\toprule
Diagnostic & Astra V2 & Opus V2\\
\midrule
$Z_\alpha/U$, s$^{-1}$ & $-4.3191$ & $-3.5807$\\
$1+Z_q/U$ & 0.5476 & 0.6735\\
$I_{yy}M_\alpha$, N$\cdot$m/rad & $-12100.5$ & $-2699.4$\\
$I_{yy}M_q$, N$\cdot$m$\cdot$s & $-4864.0$ & $-3758.8$\\
$I_{yy}\det$, kg$\cdot$m$^2$/s$^2$ & 27634.7 & 15277.0\\
\bottomrule
\end{tabular}
\end{table}

\begin{table}[H]
\centering\small
\caption{V1 and V2 pitch-derivative evidence at each version's own trim speed}\label{tab:v1v2}
\begin{tabular}{@{}lrrrr@{}}
\toprule
Quantity & Astra V1 & Astra V2 & Opus V1 & Opus V2\\
\midrule
Trim speed, m/s & 15.461 & 18.000 & 16.859 & 15.000\\
$C_{m_\alpha}$, rad$^{-1}$ & $+0.3483$ & $-0.8130$ & $-0.1921$ & $-0.2864$\\
$C_{m_q}$ & $-5.7865$ & $-4.7059$ & $-6.5909$ & $-6.6458$\\
$C_{L_q}$ & 4.7580 & 6.3022 & 5.6419 & 5.6109\\
Static restoring slope & no & yes & yes & yes\\
Reduced sign check satisfied & yes & yes & yes & yes\\
\bottomrule
\end{tabular}
\end{table}
V1 rate derivatives come from one retained mesh; V2 values use the finer of two meshes.

\subsection{Fable V2 Geometry Audit}
Fable's split tail is a plausible response to the V1 collision, but the stated rigging and swept-height envelope do not agree, so the $\pm12$~deg sweep claim cannot count as a closed clearance check. The V1 trim command of $-11.27$~deg would leave little travel if carried over; the altered tail could require a different angle, which was not solved. The retained audit also found a fuel centroid outside its stated box, unresolved drive and brace routing (a central bevel box, transverse shaft, and outboard boxes), and missing propeller pitch and speed. Engine output was stated as a requirement rather than an available curve.

\section{Integration and Installation Rounds (V3--V13)}

\subsection{V3 Integrated Returns}
The V3 prompts requested a complete-aircraft proposal and a flight-dynamics evidence plan. Astra completed on the first call; Fable and Opus were truncated at 20,000 output tokens, and independent 48,000-token retries returned complete texts. Table~\ref{tab:v3} gives the re-summed ledgers in each model's native frame.

\begin{table}[H]
\centering\small
\caption{V3 returns and arithmetic gate (CG in each model's native frame, m)}\label{tab:v3}
\begin{tabularx}{\linewidth}{@{}p{18mm}p{45mm}LL@{}}
\toprule
Return & Recomputed mass and CG & Force/moment evidence & Dynamic verdict\\
\midrule
Astra & 333.0 kg; $(-0.150889, 0, 0.218445)$ & Powered and glide trim unknown & Not assessed\\
Fable & 309.5 kg; $(1.556656, 0, 0.765670)$ & $3245-209-3036=0$~N; $-1329+436-14+907=0$~N$\cdot$m from assumed loads (E1) & Reduced estimates only\\
Opus & 361.3 kg; $(0.622676, 0, 0.460036)$ & Trim left to evaluator & Not assessed\\
\bottomrule
\end{tabularx}
\end{table}

\subsection{V10--V11 Corrections}
V10 corrected several V3 calculations without supplying new installed geometry. The first V11 request (V11a) supplied only hashes of earlier responses; all three models returned HOLD because a hash cannot reconstruct a component ledger, and the request is recorded as a protocol error. V11b supplied the full V3 and V10 texts and permitted either an explicit patch or HOLD (Table~\ref{tab:v11b}).

\begin{table}[H]
\centering\small
\caption{Disposition of the V11b feedback}\label{tab:v11b}
\begin{tabularx}{\linewidth}{@{}p{14mm}p{30mm}L@{}}
\toprule
Model & Response & Independent finding\\
\midrule
Astra & HOLD; no change & Truss, bracing, controls, and gear are not defined as occupied solids; coupling, hinge, and ground-sweep compatibility cannot be closed.\\
Fable & Seat and gear candidate & A 0.3~kg rail stop limits the seat datum to $x=0.20$--0.30~m; eight revised mass/CG cases close arithmetically. Loaded gaps, neutral point, and available power remain unknown.\\
Opus & HOLD; no change & Engine-bay occupancy and skid contact unresolved. Its assumed 13.7~kW high-case shaft demand exceeds its 13~kW target; a 15\% reserve would need 15.755~kW.\\
\bottomrule
\end{tabularx}
\end{table}

For Fable, the V11b ledger gives 309.8~kg at $x_G=1.5312$~m; the light/aft/empty and heavy/forward/empty cases give 283.8~kg at 1.5854~m and 303.8~kg at 1.4728~m. Its assumed 426~N drag at 13~m/s and $\eta_p=0.50$ require 11.076~kW at the shaft and 12.737~kW with a 15\% reserve; its raised 12.8~kW target came without an available-power curve, and its own 14.820~kW sensitivity case would require 17.043~kW with the same reserve. For Opus, the 0.55~m-long ledger box centered at $x=0.25$~m spans $x=-0.025$ to 0.525~m, not 0 to 0.5~m as written, and the corresponding box intersection is 0.000375 rather than 0.0003~m$^3$. Because ledger boxes may be inertia approximations rather than occupied solids, overlap alone does not prove a collision; the valid conclusion is that the engine-bay installation is undefined.

\subsection{V12--V13 Installation Candidates}
Astra again returned HOLD. Fable proposed a heavier engine, cooling system, drive, fuel arrangement, and revised seat stops, but its 26 rows totaled 354.3~kg rather than the claimed 353.8~kg. V13 retained every row and corrected the sum and eight loading cases; the independent ledger gives $m=354.3$~kg and $\mathbf r_G=(1.530739, 0, 0.792233)$~m. Under Fable's heavy-case assumptions, Eq.~(5) of the main article gives $P_{e,\min}=20.047$~kW without engine-mass growth, against a retained 19.5~kW target. The assumed 0.95 drive then delivers 18.525~kW to the shafts, 0.520~kW below the 19.045~kW reserved requirement; holding 19.5~kW would require $\eta_g=0.9767$. Coupling the model's unverified incremental specific engine mass of 5.1~kg/kW back into its drag equation raises the target to 20.195~kW and adds 3.543~kg. The 20~kg fuel row implies 198.5~min at the assumed 0.31~kg/kWh and 19.5~kW, not the stated 20~min.

Opus's first V12 response stopped at the output limit; a source-identical 48,000-token replay completed. Its 30 rows sum to 340.3~kg with $(x_G,z_G)=(0.703552, 0.501227)$~m, about 0.081~m aft of its V3 claim. Its declared rigid aft-skid pivot produces tail-skid contact at 12.994617~deg nose-up, with a 0.221112~m ventral-corner gap and a 0.460962~m aft propeller-tip gap at that attitude. Its assumed 18~kW engine and 0.97 drive give a paper shaft target of 17.460~kW, 1.705~kW above its high-case requirement with reserve; this does not show that a real engine supplies it or that the unspecified propeller absorbs it.

\subsection{Ground-Contact, Clearance, and Inertia Screens}
For Fable V13, with front and rear contact stations at $x_f=0.40$ and $x_r=3.20$~m, static equilibrium gives
\begin{equation}
R_f=mg\,\frac{x_r-x_G}{x_r-x_f},\qquad R_r=mg-R_f.
\end{equation}
All eight loading states give positive reactions: 2072.079 and 1403.604~N in the nominal 354.3~kg state, ranging from 1846.975 to 2188.572~N at the front and 1301.125 to 1418.494~N at the rear. In a rigid nose-down rotation about the front contact line, the skid point contacts at 20.556~deg. For Opus V12, the front upturn of the flat runner contacts the ground at 41.186~deg nose-down and a lower-front nacelle corner at 79.216~deg; all four CG projections lie between the runner endpoints. These selected-point checks do not establish first contact of the loaded aircraft.

Six one-axis rigid separations recomputed from Fable's declared intervals give a smallest gap of 0.010~m between the tank top and the upper longeron, an engine-to-frame side gap of 0.020~m, and a nominal inboard propeller-disk-to-frame gap of 0.050~m. Opus reports 0.010--0.050~m gaps near the engine and shaft, bearer and wing, gear, and control interfaces, but these were not reconstructed as solids. Positive nominal gaps are not loaded or swept clearances.

The centroid-only inertia contribution
\begin{equation}
\mathbf J_{\mathrm{parallel}}=\sum_i m_i\left[(\mathbf d_i\cdot\mathbf d_i)\mathbf I-\mathbf d_i\mathbf d_i^{T}\right],\qquad \mathbf d_i=\mathbf r_i-\mathbf r_G,
\end{equation}
gives the diagonal values
\begin{align*}
\text{Fable V13:}\quad (J_{xx},J_{yy},J_{zz})&=(282.406,\ 522.525,\ 668.278)~\text{kg}\cdot\text{m}^2,\\
\text{Opus V12:}\quad (J_{xx},J_{yy},J_{zz})&=(131.713,\ 914.293,\ 782.580)~\text{kg}\cdot\text{m}^2.
\end{align*} These are lower bounds; the intrinsic inertia of every component is missing, and no eigenvalues were computed.

\section{Fable V15 Details}

\subsection{Six-Component Status}
The V15 Fable ledger of 28 rows sums to 353.2~kg. Before the input correction described below, a power-off wing--tail balance at 13~m/s and $\alpha=5.851$~deg with a tail setting of $-4.199$~deg gave $C_L=0.79677$, with separate surface lifts of 1679.9~N (lower), 2024.2~N (upper), and $-239.98$~N (tail) and pitching-moment contributions of $-382.8$, $-609.7$, and $+992.5$~N$\cdot$m. Large opposing terms make the near-zero sum sensitive to geometry, section, and CG errors; induced drag alone was 237.8~N. Table~\ref{tab:sixaxis} records the status of the six whole-aircraft residuals. In the model's own power cases, H13W needed 16.524~kW at the shafts against an assumed 19.950~kW (a 20.7\% paper reserve), whereas H16W had a 4.164~kW deficit.

\begin{table}[H]
\centering\small
\caption{Evidence status of the six Fable V15 whole-aircraft residuals (``unknown'' does not mean zero)}\label{tab:sixaxis}
\begin{tabularx}{\linewidth}{@{}p{22mm}p{38mm}L@{}}
\toprule
Residual & Available result & Missing terms\\
\midrule
Axial force & Unknown & Profile, body, gear, and windmilling drag; installed thrust\\
Side force & Unknown & Fin, rudder, body, sideslip, and asymmetric propulsion\\
Vertical force & Partial: $L-W=+0.269$~N & Body, gear, and propeller loads; stall; flexible shape\\
Rolling moment & Unknown & Tip-control effectiveness, linkage, body, and propeller roll moments\\
Pitching moment & Partial: wing--tail $+0.161$~N$\cdot$m & Thrust line, slipstream, body, and elastic moments\\
Yawing moment & Unknown & Fin, rudder, and differential-propeller moments\\
\bottomrule
\end{tabularx}
\end{table}

\subsection{Component-Identifier Correction}
In the first lateral screen, the upper-wing center and its adjoining movable tips carried different AVL \texttt{COMPONENT} identifiers. AVL treats separate components differently in its vortex-core interaction, and its documentation requires surfaces of one component to share an identifier \cite{DrelaAVL}. Changing only the tip identifier, at unchanged geometry, mesh, angle of attack, and tail command, restored $C_L$ from 0.74700 to 0.79678 and $C_m$ from 0.00762 to printed zero, matching the earlier continuous-wing result. The associated 6.662~deg angle of attack, $-3.508$~deg tail command, and lateral slopes, and a pre-correction apparent margin of 0.53--1.23\% that depended on the fitting window, are superseded. The corrected model also places fin and rudder in one component with aligned vortex stations over $z=1.2$--1.8~m and represents the rudder's lower extension ($z=0.8$--1.2~m) separately with the same command. The earlier tail control had used an AVL hinge fraction of 0.25, which denotes an aft-chord flap; the all-moving tail now rotates normals over the full chord. No model-authored coordinates or masses were changed.

\subsection{Corrected Trim and Lateral Derivatives}
At 353.2~kg, 13~m/s, and $S=42$~m$^2$, the target is $C_L=0.796708$. The fine-mesh balance gives $\alpha=5.85995$~deg and a tail command of $-4.06808$~deg (absolute incidence $-8.06808$~deg after the $-4$~deg rigging); the coarse mesh gives 5.86131 and $-4.12009$~deg. Thirteen states per mesh comprise the neutral case and positive and negative sideslip (3 and 1.5~deg), tip-control (4 and 2~deg), and rudder (5 and 2.5~deg) perturbations. Table~\ref{tab:lat} lists the body-axis finite-difference slopes. Body-axis moments were converted to stability axes by
\begin{equation}
\begin{bmatrix}C_{l'}\\C_{n'}\end{bmatrix}=
\begin{bmatrix}\cos\alpha&\sin\alpha\\-\sin\alpha&\cos\alpha\end{bmatrix}
\begin{bmatrix}C_l\\C_n\end{bmatrix},
\end{equation}
which reconciles the finite differences with the solver's stability-axis matrix to within $2\times10^{-4}$~rad$^{-1}$ on both meshes; the fine-mesh stability-axis slopes are $C_{l'_\beta}=+0.000698$ and $C_{n'_\beta}=+0.014477$~rad$^{-1}$. Table~\ref{tab:rates} lists the quasi-steady stability-axis derivatives. The surface-only margin is 1.076\% on the coarse mesh and 0.971\% on the fine mesh.

\begin{table}[H]
\centering\small
\caption{Corrected Fable V15 body-axis finite-difference slopes, rad$^{-1}$}\label{tab:lat}
\begin{tabular}{@{}lrrr@{}}
\toprule
Slope & Coarse & Fine & Fine step difference\\
\midrule
$C_{Y_\beta}$ & $-0.035141$ & $-0.035141$ & 0.000000\\
$C_{l_\beta}$ & $-0.000764$ & $-0.000764$ & 0.000000\\
$C_{n_\beta}$ & $+0.014515$ & $+0.014515$ & 0.000000\\
$C_{l_{\delta,\mathrm{tip}}}$ & $-0.103705$ & $-0.103419$ & 0.000000\\
$C_{n_{\delta,\mathrm{tip}}}$ & $+0.015470$ & $+0.015756$ & 0.000143\\
$C_{n_{\delta_r}}$ & $-0.015355$ & $-0.015355$ & 0.000115\\
\bottomrule
\end{tabular}
\end{table}

\begin{table}[H]
\centering\small
\caption{Corrected Fable V15 quasi-steady stability-axis derivatives}\label{tab:rates}
\begin{tabular}{@{}lrr@{}}
\toprule
Derivative & Coarse & Fine\\
\midrule
$C_{L_\alpha}$, rad$^{-1}$ & $+3.457555$ & $+3.455338$\\
$C_{m_\alpha}$, rad$^{-1}$ & $-0.037195$ & $-0.033550$\\
$C_{m_q}$ & $-3.417865$ & $-3.414564$\\
$C_{L_q}$ & $+4.576653$ & $+4.574527$\\
$C_{Y_{p'}}$ & $-0.000226$ & $-0.000862$\\
$C_{Y_{r'}}$ & $+0.036361$ & $+0.036526$\\
$C_{l'_{p'}}$ & $-0.363990$ & $-0.363872$\\
$C_{l'_{r'}}$ & $+0.210586$ & $+0.210633$\\
$C_{n'_{p'}}$ & $-0.039944$ & $-0.039699$\\
$C_{n'_{r'}}$ & $-0.035442$ & $-0.035511$\\
\bottomrule
\end{tabular}
\end{table}

\section{Tail Revision and Structural Loop}

\subsection{Loading Cases and Tail-Span Trade}
All eight V15 loading cases (pilot masses of 65, 75, and 85~kg at the specified seat positions, with full or empty fuel) were re-summed; the tank structure remains when fuel is removed. Pilot intrinsic inertia was scaled with mass at unchanged body shape, and component products of inertia were not provided. Table~\ref{tab:tailload} lists the fine-mesh results for the critical light-pilot, aft-seat cases, and Table~\ref{tab:trade} the coarse-mesh tail-span trade for the light-pilot, full-fuel case. With the root at $|y|=0.55$~m and a 2.30~m half-panel, the scaled outer station is $|y|=0.55+2.30k$, the tail area is $4.60k$~m$^2$, the overall span is $1.10+4.60k$~m, and the tail mass is $8k$~kg; each half-panel centroid and thin-plate inertia were recomputed before re-summing the aircraft.

\begin{table}[H]
\centering\small
\caption{Fine-mesh loading comparison at 13 m/s}\label{tab:tailload}
\begin{tabular}{@{}llrrrr@{}}
\toprule
Geometry & Fuel, kg & Mass, kg & $\alpha$, deg & $C_{m_\alpha}$, rad$^{-1}$ & $SM$, \%\\
\midrule
Original V15 & 8 & 343.2 & 5.31818 & $+0.057983$ & $-1.6703$\\
Original V15 & 0 & 335.2 & 5.02707 & $+0.055162$ & $-1.5849$\\
Enlarged tail & 8 & 349.2 & 5.25153 & $-0.14426$ & $+3.9463$\\
Enlarged tail & 0 & 341.2 & 4.96037 & $-0.14354$ & $+3.9166$\\
Tail plus 2 kg & 0 & 343.2 & 4.94835 & $-0.09612$ & $+2.62295$\\
\bottomrule
\end{tabular}
\end{table}

\begin{table}[H]
\centering\small
\caption{Tail-span trade, light pilot and full fuel, coarse mesh}\label{tab:trade}
\begin{tabular}{@{}rrrrr@{}}
\toprule
$k$ & Tail area, m$^2$ & Aircraft mass, kg & Absolute tail angle, deg & $SM$, \%\\
\midrule
1.15 & 5.29 & 344.4 & $-4.1456$ & $-0.4558$\\
1.30 & 5.98 & 345.6 & $-2.5306$ & $+0.6693$\\
1.50 & 6.90 & 347.2 & $-1.0228$ & $+2.1721$\\
1.75 & 8.05 & 349.2 & $+0.2244$ & $+4.1450$\\
\bottomrule
\end{tabular}
\end{table}

For $k=1.75$ (all-up mass 359.2~kg nominal), all eight coarse-mesh states gave margins of 4.115--9.713\%; the two critical fine-mesh margins are 3.946 and 3.917\% with absolute tail angles of $+0.28375$ and $+0.32297$~deg, about 0.20 percentage points from the coarse values. A fixed-neutral-point screen estimates the mass increment that consumes a chosen margin:
\begin{equation}
\Delta m=\frac{m\,(x_{\lim}-x_G)}{x_r-x_{\lim}},\qquad x_{\lim}=x_N-\cref\,SM_{\mathrm{target}},
\end{equation}
where $x_r$ is the station of the added mass. For the empty-fuel case and a 3\% target this gives approximately 1.450~kg; a 2~kg point mass at the hinge, $(5.65, 0, 0.775)$~m, re-trimmed to 2.62295\%.

\subsection{Tail Loads and Beam Sizing}
Strip and surface forces were extracted at the original, enlarged, and enlarged-plus-2-kg equilibria; integrated strip lift was checked against the printed surface coefficient and for left--right symmetry. Each half-panel was treated as a clamped beam from $|y|=0.55$~m with downward self-weight under an assumed uniform panel mass (Table~\ref{tab:beam}). For a strip load $F_i$ at distance $a_i$ from the root, the tip-displacement contribution multiplied by $EI$ is $F_ia_i^2(3l-a_i)/6$, a kernel checked against end-point and uniform-load solutions. The 10~mm displacement used for the stiffness column is an exploratory parameter; 5 and 20~mm were retained as sensitivity cases.

\begin{table}[H]
\centering\small
\caption{Conditional demands for one tail half at the evaluated equilibria}\label{tab:beam}
\begin{tabular}{@{}lrrr@{}}
\toprule
Case & Upward lift, N & Root moment magnitude, N$\cdot$m & $EI$ for 10 mm, N$\cdot$m$^2$\\
\midrule
Original V15 & $-107.053$ & 168.297 & 21,630\\
Enlarged tail & $-75.469$ & 293.888 & 117,435\\
Enlarged tail plus 2 kg & $-65.727$ & 274.402 & 109,843\\
\bottomrule
\end{tabular}
\end{table}

A 210-section hollow-rectangle trade used the clear-wood mean for Sitka spruce at 12\% moisture content, $E=10.8$~GPa and specific gravity 0.40, giving a density of $0.40\times1000\times1.12=448$~kg/m$^3$ \cite{Senalik2021}. These modern data are evaluator inputs, not information supplied to the models, and clear-wood values are not design allowables. With the original tail mass retained and beam self-weight added, the lightest section meeting the 20~mm screen was a $160\times160$~mm box with 3~mm walls; the two beams add 6.794~kg, the first-order tip displacement is 17.29~mm, and re-trimming the light-pilot, empty-fuel case on the coarse mesh gives $SM=-0.221\%$. That branch was rejected.

\subsection{Braced-Tail Calculation}
In the braced concept (Fig.~5 of the main article), two $120\times100$~mm boxes with 4~mm walls occupy the hinge line, a 40~mm square mast extends 0.35~m above and below it, and four 4~mm wires join the mast ends to the outer tail stations. The wire horizontal span is 4.575~m from the centerline, whereas the beam's exposed length is 4.025~m from its root. The calculation couples a first-order bending beam to geometrically changing, tension-only wires with zero initial prestress, wire modulus 200~GPa, and density 7850~kg/m$^3$ (evaluator assumptions). At the evaluated download, the upper wire is active and the lower wire slack. The tip displacement is 11.49~mm (39.80~mm unbraced), the root moment 139.21~N$\cdot$m, and the upper-wire tension 487.89~N. Multiplying the strip loads and weight by three, as a scaling exercise rather than a derived 3-g case, gives 32.43~mm and 1417.29~N. The boxes, wires, and mast weigh 6.116, 1.810, and 0.502~kg (8.429~kg), leaving 5.571~kg of the 14~kg allocation. Beam-column effects, local buckling, joint slip, load reversal, torsion, and flutter remain unanalyzed.

\section{V16 Details}

\subsection{Response Record and Loading Table}
All three V16 responses were eventually complete. Astra and Opus completed their first requests; Fable required separately preserved attempts after truncation, a transport timeout, and an invalid-request response, and its final request asked for a compact structured response with unchanged scientific content. Table~\ref{tab:v16} lists the independently re-trimmed loading states plotted in Fig.~6a of the main article. The model's fixed-neutral-point estimates are not used; each margin is $-C_{m_\alpha}/C_{L_\alpha}$ at the newly solved equilibrium.

\begin{table}[H]
\centering\small
\caption{V16 Fable lifting-surface equilibria at 13 m/s (fine mesh)}\label{tab:v16}
\begin{tabular}{@{}rrrrrrr@{}}
\toprule
Pilot, kg & Seat $x$, m & Fuel, kg & Mass, kg & $\alpha$, deg & Tail, deg & $SM$, \%\\
\midrule
75 & 0.10 & 8 & 365.106 & 6.026 & $-0.661$ & 7.006\\
75 & 0.15 & 8 & 365.106 & 5.986 & $-0.483$ & 6.423\\
75 & 0.05 & 8 & 365.106 & 6.065 & $-0.839$ & 7.589\\
75 & 0.10 & 0 & 357.106 & 5.733 & $-0.621$ & 7.039\\
65 & 0.15 & 8 & 355.106 & 5.465 & 0.262 & 4.006\\
65 & 0.15 & 0 & 347.106 & 5.174 & 0.302 & 3.978\\
85 & 0.05 & 8 & 375.106 & 6.600 & $-1.637$ & 10.031\\
85 & 0.05 & 0 & 367.106 & 6.305 & $-1.597$ & 10.122\\
\bottomrule
\end{tabular}
\end{table}

\subsection{Tail-Sweep Envelope}
Across the full tail travel, the zero-thickness chord-line envelope spans $x=5.400$ to 6.400~m, whereas the response reported 5.410 to 6.371~m, excluding the zero-angle position. With the rotation sign consistent with the reported vertical envelope, the mast-top center spans $x=5.553527$ to 5.698711~m and its bottom 5.601289 to 5.746473~m; the response assigned one range to both. Correcting these centerline envelopes does not establish solid clearance, and no collision is claimed from the discrepancy alone.

\subsection{Speed--Power Table}
Table~\ref{tab:speedpower} lists the heavy-case values plotted in Fig.~6b of the main article. Reserve is $20.045/P_h-1$, and headroom is $20.045-P_h$ in kilowatts. At 13~m/s the shortfall against $1.15P_h$ is 0.716~kW, but available power still exceeds demand by 1.992~kW; the 15\% criterion is an exploratory screen. Printed lift residuals at 12 and 16~m/s are below 0.015~N, with absolute tail incidences of $-2.239$ and $-0.595$~deg.

\begin{table}[H]
\centering\small
\caption{Heavy-case (375.106 kg) conditional surface and power results}\label{tab:speedpower}
\begin{tabular}{@{}rrrrrr@{}}
\toprule
$V$, m/s & $\alpha$, deg & $C_{D,\mathrm{ind},s}$ & $P_h$, kW & Reserve, \% & Headroom, kW\\
\midrule
12 & 9.094 & 0.079577 & 16.362 & 22.51 & 3.683\\
13 & 6.600 & 0.058103 & 18.053 & 11.03 & 1.992\\
16 & 1.902 & 0.026329 & 26.037 & $-23.01$ & $-5.992$\\
\bottomrule
\end{tabular}
\end{table}

\subsection{Astra and Opus Propeller Audits}
Astra's one-cell propeller calculation was reproduced and refined to 128 radial cells with its assumed polar and uniform induction retained; at 15~m/s the shaft demand rises from 16.618 to 18.040~kW, 0.960~kW below its assumed 19~kW ceiling. For Opus, a 192-cell calculation at 13~m/s and 500~rpm gives 18.953~kW, above its 17.46~kW shaft target. An assumed constant crank torque of 107.43~N$\cdot$m gives an equilibrium at 483.886~rpm, 16.897~kW, and 896.997~N of thrust; an assumed constant shaft power gives 488.406~rpm and 921.669~N. Neither characteristic is an engine map, and same-speed drag for the revised aircraft, tip losses, and measured section data are missing.

\section{Data and Code}
The archive contains the scripts for geometry checks, AVL input generation and parsing, force and moment bookkeeping, derivative screening, the reduced sign check, figure generation, and archive checks, together with frozen inputs, outputs, and checksum manifests. A four-state longitudinal/lateral matrix assembler is included but has been tested only with synthetic inputs. Records from V14 onward, including the V15 lateral screen, loading envelope, tail trade, structural loop, and V16 audits, accompany the author's local package and must be added to a fixed public release before publication.

\bibliography{references}